# Spectroscopic evidence of P-controlled Mn level hybridization in (Ga,Mn)(As,P)

Oksana Yastrubchak[1,*], Nataliia Tataryn[1], Sergii Mamykin[1], Volodymyr Romanyuk[1], Olga Kondratenko[1], Olena Fedchenko[2], Yaryna Lytvynenko[2], Olena Tkach[2], Katerina Medjanik[2], Dmitry Vasilyev[2], Gerd Schönhense[2], Hans-Joachim Elmers[2], Yuko Ichiyanagi[3], Tadeusz Wosinski[4], Jacek K. Furdyna[5], Xinyu Liu[5], Badih A. Assaf[5].

[1]V. E. Lashkaryov Institute of Semiconductor Physics, National Academy of Sciences of Ukraine, U-03028 Kyiv, Ukraine,
[2]Johannes Gutenberg-Universität Mainz, Institut für Physik, 55128 Mainz, Germany
[3]Department of Physics, Graduate School of Engineering Science, Yokohama National University, Yokohama, Kanagawa, Japan
[4]Institute of Physics, Polish Academy of Sciences, Aleja Lotnikow 32/46, PL-02668, Warsaw, Poland
[5]Department of Physics and Astronomy, University of Notre Dame, Notre Dame, IN 46556 USA
*Corresponding author e-mail: plazmonoki@gmail.com

## Abstract:

In the ferromagnetic semiconductors of the III-Mn-V type, Mn provides the magnetic species and mobile charge carriers that are responsible for itinerant exchange interactions. The nature of the Mn-derived electronic states in these compounds, and their degree of hybridization with the host’s valence band, remains an open question, partly because it is difficult to tailor the electronic structure without varying the Mn concentration. In this study, we demonstrate that phosphorus incorporation in quaternary (Ga,Mn)(As,P) increases the energy separation between the Mn-derived levels and the host valence band. This process systematically tunes *p–d* hybridization, without changing the Mn concentration. Using spectroscopic ellipsometry, we observe broad optical absorption features between 2.0 and 2.8 eV in samples with low P concentration. We associate these features with transitions involving Mn-derived states hybridized with the valence band. These features weaken upon annealing, consistent with valence-band-like behavior. In contrast, high P concentrations produce a sharp, annealing-resistant absorption peak between 2.6 and 2.9 eV. This peak is attributed to localized, atomic-like Mn *dd*-like transitions. Hard X-ray angle-resolved photoemission spectroscopy measurements show that Mn incorporation shifts the host valence band toward the Fermi level, while increasing P concentration shifts it away at constant Mn content. Together, the optical and photoemission results demonstrate a crossover from strongly hybridized, valence-band-like Mn-derived states at low P content to increasingly localized Mn-centered impurity states at high P content. These findings establish (Ga,Mn)(As,P) as a versatile platform for tuning impurity-state hybridization and exploring the fundamental physics of magnetic semiconductors chemically.

# I. Introduction

Ferromagnetic semiconductors (FMSs) based on (III,Mn)V alloys have long served as model systems for exploring spin–charge interactions and engineered magnetic functionalities [1]. Their investigation established the groundwork that has benefited the development of spintronic functionalities and the discovery of magnetic materials that are currently of interest such as monolayer magnets, magnetic van der Waals materials and magnetic topological insulators [2, 3]. In ternary III-Mn-V alloys, Mn provides both the magnetic species and charge carriers that enable itinerant hole-mediated magnetic order. Therefore, it is difficult to modify the electronic structure without changing the density of magnetic species.

Alloying the (Ga,Mn)As matrix with elements such as In, P, or Bi provides an additional route to engineer the electronic structure by modifying lattice parameters and band alignment [4–9]. In particular, (Ga,Mn)(As,P) offers a unique platform in which Mn-induced states and host band structure can be tuned independently via the Mn concentration, thermal annealing and P/As ratio [9]. In this system, the substitutional Mn (MnGa) ions act as acceptors with an impurity binding energy that increases from ~ 0.11 eV in (Ga,Mn)As [10] to ~ 0.4 eV in (Ga,Mn)P [11], enabling a systematic weakening of *p–d* hybridization by varying the P/As ratio.

A central issue in (III,Mn)V systems concerns the nature of the Mn–derived electronic states. In particular, it is unclear whether Mn forms weakly coupled, impurity-like states, or states that are strongly hybridized with the host valence band [12–14]. The strength of the hybridization between the Mn 3*d* states and the anion *p* states of the host lattice governs this behavior. This determines the character of the Mn–derived states and the overall exchange interaction mechanism, ranging from impurity-like exchange in the weak-hybridization limit to valence-band–assisted interactions in the strong-hybridization regime.

In the present study, we use a combination of spectroscopic ellipsometry (SE) and hard X-ray angle-resolved photoemission spectroscopy (HARPES), to reveal the impact of P incorporation and post-growth annealing on the electronic structure of (Ga,Mn)(As,P). This is achieved by exploiting the fact that P increases the energy separation between the Mn–derived levels and the host valence band. At low P concentrations, SE reveals features characteristic of III-V semiconductor band structures, alongside a broad spectral enhancement between 2.0 and 2.8 eV. This spectral weight is evidence of transitions between Mn deep *d*-levels and Mn–derived states that are likely hybridized with the valence band, and appears as a broad Lorentzian absorption in the dielectric function. The Lorentzian feature weakens upon annealing, which is consistent with a valence-band-like behavior. However, at high P concentrations, SE reveals a sharp and robust absorption peak between 2.6 and 2.9 eV, which we attribute to atomic-like Mn *dd*-like-transitions. This feature remains sharp after annealing. These findings demonstrate how changing the P concentration in (Ga,Mn)(As,P) tunes the hybridization state of the Mn–derived levels. The optical gap extracted from SE remains nearly constant across the board, changing by less than 0.2 eV for $0.11 < y < 0.31$. HARPES measurements confirm that, when comparing pristine samples with Mn-containing samples, the host valence band shifts upward in energy towards the Fermi level. However, it shifts downward relative to the Fermi level with increasing P concentration at equal Mn content. Overall, we demonstrate how variation in the energy gap between the Mn–derived levels and the valence band edge impacts the strength of hybridization between these two levels.

## II. Materials

We studied 30-nm thick $(Ga_{1-x}Mn_x)(As_{1-y}P_y)$ layers with Mn contents $x = 0.07$ and various contents of P in the range $y = 0.11 – 0.31$. All samples were grown at 230°C by molecular beam epitaxy (MBE) on (001)-oriented GaAs substrates [15]. For photoemission studies, the epitaxial layers were grown on *p*-type conducting substrates to prevent charging effects. After the growth, the (Ga,Mn)(As,P) epitaxial layers were annealed at 250°C for 1h under a flow of nitrogen to improve the magnetic and transport properties of the layers by promoting out-diffusion of Mn interstitials [16, 17]. All studied samples, including Ga(As,P) reference samples, are listed in Table I. The structural and magnetic properties of the (Ga,Mn)(As,P) layers were determined by standard high-resolution X-ray diffractometry (HRXRD) [18,19] and superconducting quantum interference device (SQUID) magnetometry (results shown in the Supplemental Material [20]).

| $(Ga_{1-x}Mn_x)(As_{1-y}P_y)$ | Lattice parameters (Å) | | Misfit $f$ (%) | Out-of-plane strain $\varepsilon_{\perp}$ (%) |
| --- | --- | --- | --- | --- |
| | Vertical, $c$ | Relaxed, $a_{relax}$ | | |
| $x = 0, y = 0.05$ | 5.6332 | 5.6427 | 0.182 | -0.168 |
| $x = 0, y = 0.15$ | 5.5959 | 5.6230 | 0.531 | -0.482 |
| $x = 0.07, y = 0. 11$ | 5.6433 | 5.6480 | 0.088 | -0.083 |
| $x = 0.07, y = 0. 26$ | 5.5885 | 5.6191 | 0.599 | -0.545 |
| $x = 0.07, y = 0. 31$ | 5.5675 | 5.6080 | 0.796 | -0.722 |

**Table I.** Sample list, showing, the lattice parameters, the nominal misfit $f$ (%) compared to GaAs and the out-of-plane strain $\varepsilon_{\perp}$.

## III. Methods

The optical dielectric function of each layer is then measured using spectroscopic ellipsometry (SE) at room temperature [26–28]. SE probes the near-surface region, up to a deepness that is dependent on the penetration depth of the incident polarized light. The SE experiments were conducted using a SE-2000 Semilab multi-angle spectroscopic ellipsometer, which is capable of determining the optical properties and thicknesses of the layers. The spectral dependencies of the ellipsometry angles, $\Psi(\lambda)$ and $\Delta(\lambda)$, are obtained from the SE measurements and used to calculate the effective complex dielectric function, $\boldsymbol{\varepsilon_1 + i\varepsilon_2}$, of the layered material under investigation. Here, $\boldsymbol{\varepsilon_1}$ and $\boldsymbol{\varepsilon_2}$ represent the real and imaginary parts of the dielectric function, respectively. The imaginary part of the dielectric function was evaluated for all layers using SE data collected at three incidence angles (65°, 70°, 75°) for better computational accuracy.

The valence band dispersion and density of states of the (Ga,Mn)(As,P) layers were measured using hard-X-ray angle-resolved photoemission spectroscopy (HARPES) [29, 30]. Unlike ARPES studies in the vacuum ultraviolet (VUV) range [31, 32], HARPES has the advantage of increased bulk sensitivity, which avoids the particularly strong effects of band bending in GaAs caused by native oxides, surface states, and surface photovoltaic effects. Hard X-ray ARPES experiments were conducted at beamline P22 of the storage ring Petra III at DESY in Hamburg, Germany, using the time-of-flight momentum microscope end station [29, 30]. The footprint of the photon source is approximately $20 \times 50$ $\mu m^2$. Data analysis was conducted using the previously described data processing scheme [4]. During data acquisition, the sample temperature was kept at 25 K to minimize the Debye–Waller scattering of photoelectrons. The photon bandwidth, which defines the energy resolution of the HARPES experiment, was set to 100 meV at a photon energy of 3300 eV using a Si(220) double-crystal monochromator. The photon energy was chosen to cut the three-dimensional Brillouin zone in the **Γ-X-K** plane, under the assumption of a free-electron final-state model [33].

# IV. Experimental Results

## *A. Spectroscopic ellipsometry results*

We first discuss the SE measurements obtained in the spectral range of 0.5 to 5 eV. Figure 1 shows the experimental real (top row) and imaginary (bottom row) parts of the dielectric function for all as grown and annealed (Ga,Mn)(As,P) layers and for the Ga(As,P) reference samples. The following features are visible when the reference samples are compared to the Mn-containing samples. (i) The qualitative features, consisting of an increase in absorption up to nearly 3 eV, followed by a minimum in $\varepsilon_2$ between 3.5 and 4.0 eV, are visible across all samples. (ii) For $y = 0.11$ (Fig. 1 (b)), a large spectral weight is visible below 1.5 eV, particularly after annealing. This feature is attributed to the free carriers. (iii) As shown in Fig. 1(c,d), increasing $y$ appears to weaken the free carrier contributions. However, a significant amount of spectral weight builds up at high energy and can be resolved as an additional absorption labelled Lorentzian in Fig. 1(d) where $y$ reaches 0.31. The quantitative analysis discussed next sheds light on the origin of these features, as well as on how the band structure of the system evolves with increasing P concentration.

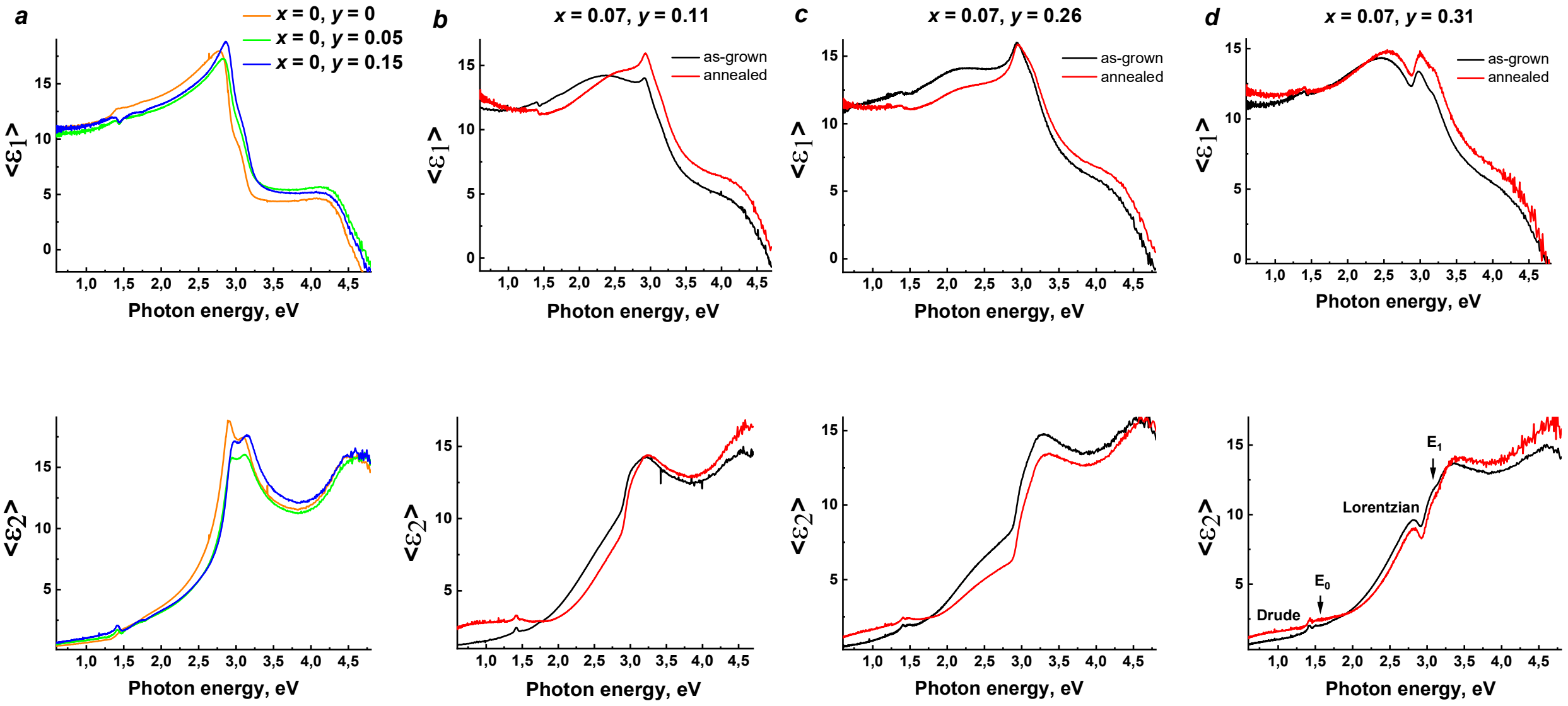

**Fig. 1.** Spectral dependencies of $\varepsilon_1$ - real part and $\varepsilon_2$ - imaginary part of the pseudo dielectric function for the as-grown Ga(As,P)/GaAs (*a*), and as-grown and annealed $(Ga_{0.93}Mn_{0.07})(As_{0.89}P_{0.11})/GaAs$ (*b*), $(Ga_{0.93}Mn_{0.07})(As_{0.74}P_{0.26})/GaAs$ (*c*), and $(Ga_{0.93}Mn_{0.07})(As_{0.69}P_{0.31})/GaAs$ (*d*) heterostructures. The arrows indicate the energy position of the $E_0$ ($\mathbf{\Gamma_8 \rightarrow \Gamma_6}$) and $E_1$ ($\mathbf{L_{4,5} \rightarrow L_6}$) optical transitions.

We employ a model based on the set of critical-point energies and a corresponding formalism developed by Adachi [34] to calculate the dielectric function for all the layers. These energies include the optical band gap $E_0$, and $E_1$ representing $\mathbf{L_{4,5} \rightarrow L_6}$ optical transition known to occur in III-V semiconductors. The modeling and fitting process were conducted using Semilab SEA (Win Elli 3) V 1.7.9 software. The whole description of the fitting procedure is described in the Supplementary material.

Using the Drude model, we derive the electrical properties and doping (hole) concentration of the material. For the Drude part, we obtain the conductivity ($\sigma$) as $\sigma = \frac{\varepsilon_0 E_p^2}{E_\Gamma \cdot \hbar} = e\mu N$, the resistivity ($\rho$) as $\rho = 1/\sigma$, and the doping (hole) concentration ($N$) as $N = \frac{m^* \varepsilon_0 E_p^2}{\hbar^2 e^2}$, where $\hbar$ is the reduced Planck constant, $m^*$ - effective mass of carriers, $\varepsilon_0$ - dielectric permittivity of free space, $e$ - elementary charge, $E_p$ - plasma resonance energy and $E_\Gamma$ - broadening (damping) energy. The Drude model accounts for the spectral weight attributed to free carriers, as shown in Fig. 1(b). The additional spectral weight observed at large $y$ is accounted for by an independent Lorentz contribution $E_L$.

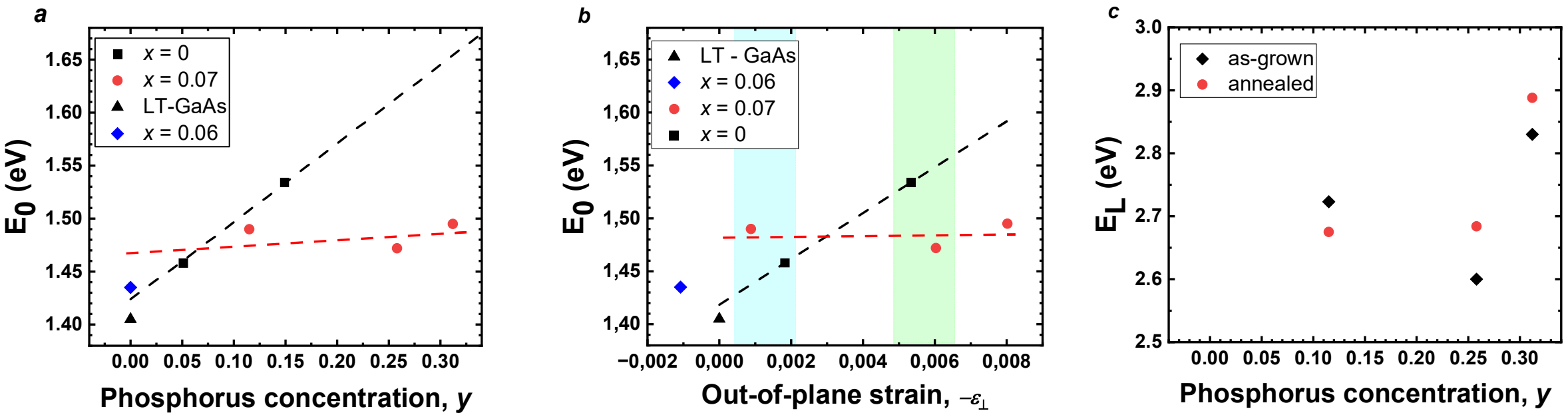

**Fig. 2.** $E_0$ as a function of P concentration $\boldsymbol{y}$ (*a*) and out-of-plane strain, $\varepsilon_\perp$ (*b*) for Ga(As.P) and annealed (Ga,Mn)(As,P). (*c*) $E_L$ versus P concentration for as-grown and annealed (Ga,Mn)(As,P). The $E_0$ data for GaAs and $(Ga_{0.94}Mn_{0.06})As$ are taken from [35]. The black dashed lines plot the behavior of $E_0$ calculated for Ga(As,P) after including the impact of strain with values taken from Table I. The red dashed line is a guide to the eye.

The results of the SE measurements and the corresponding fits are presented in Table II and depicted in Fig. 1. The full set of SE model parameters is presented in supplementary Table S-I. The evolution of the main optical transitions $E_0$ and $E_L$ for the epitaxial layers are presented in Fig. 2. The experimental data for Ga(As,P) are compared with the calculated dependence shown in Fig. 2 as black dashed lines, which account for the tensile strain estimated from HRXRD measurements.

The $E_0$ transition energy in the reference Ga(As,P) layers increases in energy as the P concentration increases as shown in Fig. 2(a). The dashed line shown in figures includes the impact of strain. For the (Ga,Mn)(As,P) layers, $E_0$ is consistently lower in energy compared to Ga(As,P) and does not exceed 1.495 eV. The nearly constant $E_0$ is consistent with a picture of the band structure where the Fermi level remains pinned, as the valence band edge drops in energy with increasing P. In Fig. 2(b) we plot $E_0$ with respect to the out-of-plane strain determined from X-ray diffraction. Again, for Ga(As,P) $E_0$ increases with increasing $|\varepsilon_\perp|$, but for (Ga,Mn)(As,P), it remains unchanged. It is well-known that levels originating from Mn hybridize with the valence band edge, creating a region of high density-of-states near the Fermi level as discussed in ref. [12, 36]. However, the exact orbital character of these levels remains unsettled.

| $(Ga_{1-x}Mn_x)(As_{1-y}P_y)$ | $\boldsymbol{E_0}$ (eV) | $\boldsymbol{E_L}$ (eV) | *Gamma of* $\boldsymbol{E_L}$ (eV) | $N$ ($cm^{-3}$) | $\boldsymbol{T_C}$ (K) |
| --- | --- | --- | --- | --- | --- |
| $\boldsymbol{x}$ = 0, $\boldsymbol{y}$ = 0.05 | 1.458 ± 0.02 | - | | - | - |
| $\boldsymbol{x}$ = 0, $\boldsymbol{y}$ = 0.15 | 1.534 ± 0.003 | - | | - | - |
| **x** = 0.07, **y** = 0. 11 | 1.500 ± 0.004 | 2.675 ± 0.1 | 0.339 ± 0.5 | 6.55E+20 ± 7E+19 | 60 |
| $\boldsymbol{x}$ = 0.07, $\boldsymbol{y}$ = 0. 11 annealed | 1.490 ± 0.02 | 2.723 ± 0.1 | 0.531 ± 0.3 | 1.61E+21 ± 8E+19 | 110 |
| $\boldsymbol{x}$ = 0.07, $\boldsymbol{y}$ = 0. 26 | 1.485 ± 0.004 | 2.684 ± 0.2 | 0.791 ± 0.4 | 7.18E+20 ± 1E+20 | 30 |
| $\boldsymbol{x}$ = 0.07, $\boldsymbol{y}$ = 0. 26 annealed | 1.472 ± 0.006 | 2.600 ± 0.1 | 0.449 ± 0.3 | 6.03E+20 ± 1 E+21 | 70 |
| $\boldsymbol{x}$ = 0.07, $\boldsymbol{y}$ = 0. 31 | 1.466 ± 0.005 | 2.888 ± 0.03 | 0.656 ± 0.08 | 1.44E+20 ± 6E+20 | 27 |
| $\boldsymbol{x}$ = 0.07, $\boldsymbol{y}$ = 0. 31 annealed | 1.495 ± 0.015 | 2.830 ± 0.02 | 0.342 ± 0.06 | 3.20E+20 ± 3E+20 | 70 |

**Table II.** List of samples showing the optical band gap $E_0$, the Lorentzian-shaped transition $E_L$ and its half-width *Gamma*, hole concentration $N$, and Curie temperature $T_C$.

An additional narrow Lorentzian-shape peak at 2.8 eV is observed for $(Ga_{0.93}Mn_{0.07})(As_{0.69}P_{0.31})$, as shown in Fig. 1(d), and allows us to shed light on the nature of Mn-derived levels. In comparison, for $(Ga_{0.93}Mn_{0.07})(As_{0.89}P_{0.11})$ and $(Ga_{0.93}Mn_{0.07})(As_{0.74}P_{0.26})$, only a broad enhancement of the SE response is observed in the 2.0–2.6 eV range. Upon annealing, the intensity of this feature decreases at lower P ($y = 0.11$ and 0.26; Fig. 1(b,c)). The Lorentzian remains pronounced at higher P ($y = 0.31$; Fig. 1 (d)) even after annealing. The dependence of $E_L$ – the peak energy of the Lorentzian absorption – on P content is shown in Fig. 2(c). The emergence of this additional absorption, seen as a sharp Lorentzian for high P content ($y = 0.31$) and as a broad spectral weight for lower P content ($y = 0.26$ and $y = 0.11$) suggests that the character of the states involved in this transition is altered. We interpret the Lorentzian as an absorption originating from Mn deep *d*-levels, which is similar to previous findings from spectroscopy measurements on II-Mn-VI semiconductors [37]. At high P concentration, the valence band is far below the in-gap Mn-derived levels, allowing *dd-like*-transitions to appear atomic-like. With decreasing P content, the valence band rises in energy, generating a stronger hybridization with Mn levels, effectively favoring a mixing of *d*-levels with As *p*-like states. As a result, the Lorentzian-shape peak is broadened as those levels acquire a dispersive character and it is nearly suppressed at $y = 0.11$ (Fig. 1(b), vs Fig. 1(d)). It is also worth noting that upon annealing, this absorption is further suppressed for $y = 0.11$ and $y = 0.26$ suggesting that level occupancy partially dictates whether or not this transition is allowed.

## *B. Hard X-ray Angle-Resolved Photoemission Spectroscopy*

The following HARPES measurements are presented to shed light on the shape of the valence band dispersion. Please note that only annealed (Ga,Mn)(As,P) samples are considered here. Figure 3 shows the photoemission intensity distributions at a constant binding energy, obtained from HARPES in the **Γ-X-K** plane for two as-grown Ga(As,P) samples and two annealed (Ga ,Mn)(As,P) samples, presented as constant energy maps. The energy reference (0 eV) is set at the Fermi level, $E_F$,with the position of $E_F$ referenced to that determined from the spectrum of the metallic sample carrier (Cu). This reveals the dispersion of the light-hole (LH) band. Sections at $E_F$ and at $(E\text{-}E_F) = 0.5$ eV reveal circular LH and split-off (SO) energy cuts, respectively.

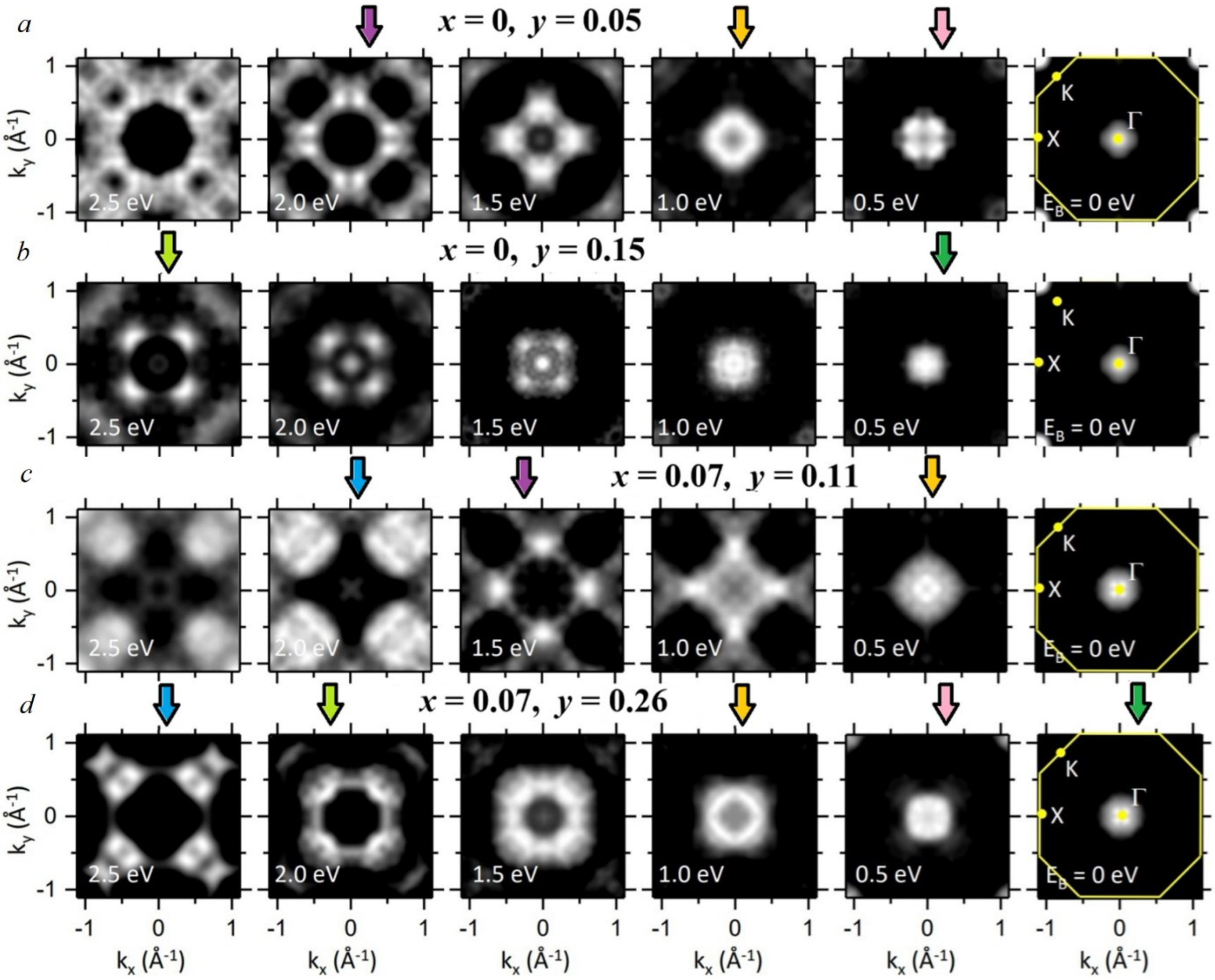

**Fig. 3.** Series of $k_x - k_y$ maps at the indicated binding energies $(E\text{-}E_F)$ for (a) as-grown $Ga(As_{0.95}P_{0.05})$, (b) as-grown $Ga(As_{0.85}P_{0.15})$, (c) annealed $(Ga_{0.93}Mn_{0.07})(As_{0.89}P_{0.11})$, (d) annealed $(Ga_{0.93}Mn_{0.07})(As_{0.74}P_{0.26})$ samples. The Brillouin zone is indicated in the rightmost panels (yellow lines). Colored arrows indicate constant energy maps that are qualitatively similar across a pair of samples.

At larger binding energies, the LH band undergoes fourfold distortion, indicating different electron dispersions along the **Γ-X** and **Γ-K** directions. To emphasize the band dispersion, the momentum-resolved intensity, $I(E\text{-}E_F,k_x,k_y)$, was divided by the intensity integrated over the Brillouin zone, and the momentum-independent background intensity was subtracted. It should be noted that, due to this normalization, the band edges near the Fermi level appear brighter. At $E_F$, the valence band edge appears larger in diameter in Mn-doped layers. Using a different intensity scale for different energy cuts enables more detail to be observed.

The sets of constant energy maps indicate that the samples can be divided into two groups. For the first group, these images are qualitatively similar for $Ga(As_{0.95}P_{0.05})$ (Fig. 3(a), purple) and $(Ga_{0.93}Mn_{0.07})(As_{0.89}P_{0.11})$ (Fig. 3(c), purple). $Ga(As_{0.95}P_{0.05})$ and $(Ga_{0.93}Mn_{0.07})(As_{0.89}P_{0.11})$ also have comparable lattice parameters according to the Table I. For the second group, we also find qualitatively comparable images for $Ga(As_{0.85}P_{0.15})$ (Fig. 3(b), green) and $(Ga_{0.93}Mn_{0.07})(As_{0.74}P_{0.26})$ (Fig. 3(d), green). These two samples are also found to have comparable lattice parameters (Table I). In both groups, the Mn-containing samples appear to exhibit valence bands shifted upward in energy towards $E_F$ compared to pristine samples. The most pronounced upwards energy shift of the valence band is observed for $(Ga_{0.93}Mn_{0.07})(As_{0.89}P_{0.11})$. It is visible when comparing images highlighted by the yellow arrow in Fig. 3(a,c,d). Mn incorporated in Ga(As,P) thus compensates the downward shift of the valence edge with respect to the $E_F$, induced by P.

The comparison between $(Ga_{0.93}Mn_{0.07})(As_{0.89}P_{0.11})$ (Fig. 3(c), blue and yellow) and $(Ga_{0.93}Mn_{0.07})(As_{0.74}P_{0.26})$ (Fig. 3(d) blue and yellow) further confirms that the valence band shifts down in energy with respect to $E_F$ as the P concentration is increased even when Mn is incorporated. The downward shift of the valence band is needed to explain the decreasing degree of hybridization, which eventually causes Mn levels to yield the sharp *dd-like* transition observed as a Lorentzian absorption in Fig. 1(d).

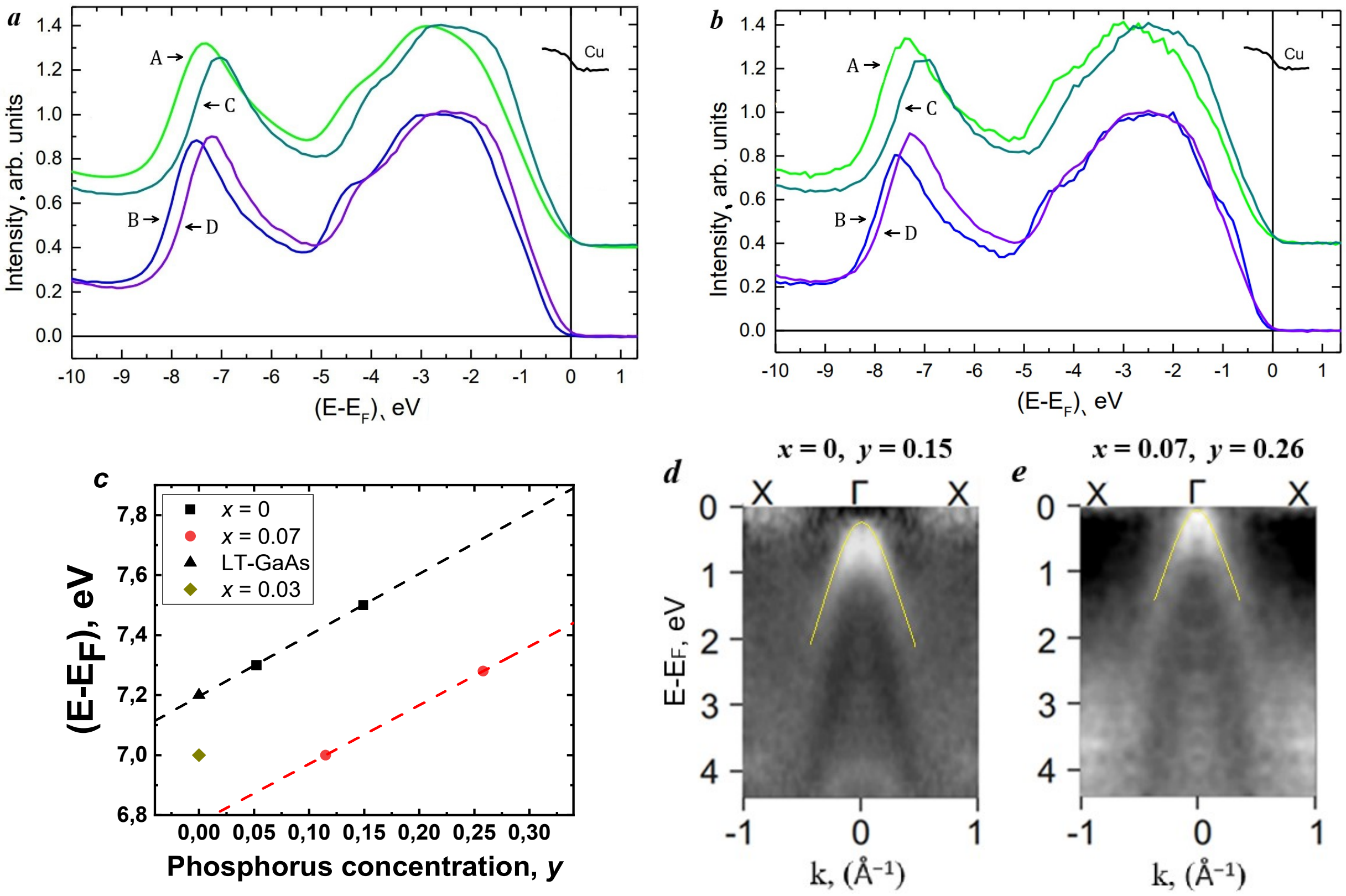

**Fig. 4.** Photoelectron spectra for the (sample A) $Ga(As_{0.95}P_{0.05})$, (sample B) $Ga(As_{0.85}P_{0.15})$, (sample C) $(Ga_{0.93}Mn_{0.07})(As_{0.89}P_{0.11})$, (sample D) $(Ga_{0.93}Mn_{0.07})(As_{0.74}P_{0.26})$ layers integrated in momentum space over a circle centered at the **Γ** - point with radius (*a*) $R_1 = 0.5$ $Å^{-1}$ and (*b*) $R_2 = 0.1$ $Å^{-1}$. The intensity is normalized at $(E-E_F) = 2$ eV. The Fermi edge for the Cu-carrier is shown as reference for the binding-energy scale. The spectra have been vertically offset for clarity. (*c*) Energy position of the light hole band edge at the **X**-point (7 eV maximum) $(E-E_F)$ versus P concentration, $y$ for samples with and without Mn doping. The data for GaAs and $(Ga_{0.97}Mn_{0.03})As$ (dark yellow diamond) taken from [38]. Band dispersion plots $E_B$ versus $k\|$ along the **Γ-X** direction for the $Ga(As_{0.85}P_{0.15})$ (*d*) and annealed $(Ga_{0.93}Mn_{0.07})(As_{0.74}P_{0.26})$ (*e*) layers. Yellow parabolas indicate the LH sub-bands.

Figure 4 (a,b) shows the integrated valence band photoemission intensity near the $\mathbf{\Gamma}$-point (i.e. near normal emission) for Ga(As,P) on the one-hand, and for the annealed $(Ga_{0.93}Mn_{0.07})(As_{0.89},P_{0.11})$ and $(Ga_{0.93}Mn_{0.07})(As_{0.74},P_{0.26})$ layers on the other. For all samples, the position of $E_F$ on the energy scale is referenced to that determined from the spectrum of the metallic sample carrier (Cu), with identical instrumental settings being used [7] to eliminate the impact of variations in photon energy and sample voltage on the spectra. The angle-integrated spectra provide information on the total density-of-states (DOS). The highest DOS at $E_F$ is observed for $(Ga_{0.93}Mn_{0.07})(As_{0.89}P_{0.11})$. The enhanced DOS observed in Mn-containing samples persists down to a binding energy of approximately 2 eV. Below 1 eV, the density of states originates exclusively from the heavy- and light- hole bands. The maxima observed at binding energies $(E\text{-}E_F) \approx 3$ and 7 eV (Fig. 4(a,b)) are attributed to the lower band edges of the heavy- and light-hole bands at the **X** points of the Brillouin zone, respectively. We label the light-hole band edge at **X** as $(E\text{-}E_F) \approx 7$ eV. It also shifts by 0.4 eV toward lower binding energies in Mn containing layers, when compared to pristine layers with similar As:P ratio (Fig. 4(c)).

The shape of the photoemission spectra and the magnitude of the shift are similar at higher binding energies, but the shift decreases in the region close to the Fermi level. Specifically, for $(Ga_{0.93}Mn_{0.07})(As_{0.89}P_{0.11})$ the magnitude of this shift remains constant across the energy range and decreases only in the immediate vicinity of the Fermi level (Fig. 4 (a)). For $(Ga_{0.93}Mn_{0.07})(As_{0.74}P_{0.26})$, the shift also decreases with decreasing binding energy (Fig. 4(b)). The 0.4 eV shift of the features in the HARPES spectra at $(E\text{-}E_F) = 7$ eV towards lower binding energies in Mn-doped layers (Fig. 4(c)), compared to Mn - free layers with a similar As:P ratio, is consistent with a similar shift reported by Gray et al. for GaAs and $(Ga_{0.97}Mn_{0.03})As$ epitaxial layers [38]. However, because this shift vanishes as we approach 0 eV, it is difficult to make use of it to determine the position of the valence band edge.

Figure 4(d,e) shows the valence-band dispersions of $Ga(As_{0.85}P_{0.15})$ and annealed $(Ga_{0.93}Mn_{0.07})(As_{0.74}P_{0.26})$ layers. The energy reference (0 eV) is set at the Fermi level and the position of $E_F$ on the energy scale is referenced to that determined from the spectrum of the metallic sample carrier (Cu). We highlight that both the pristine sample (Fig. 4(d)) and the Mn-containing sample (Fig. 4(e)) exhibit spectra where the valence band edge is visible, despite the 0.4 eV shift in spectra that is seen at 7 eV.

## V. Discussion

The combined optical, and photoemission results provide a coherent picture of how the incorporation of phosphorus modifies the character of Mn levels in (Ga,Mn)(As,P). The nature of the Mn-induced acceptor state evolves as a function of its energetic separation from the valence-band maximum. The evolution of this separation in energy with P concentration can be visualized using HARPES. When the acceptor level is close to the valence band edge, the Mn levels retain a predominantly hybridized, valence-band–like character and are partially localized on neighboring anion sites. As the valence band edge moves further away from the Mn levels with increasing P content, the character of the Mn levels becomes increasingly Mn – centered. This leads to stronger localization on the Mn 3*d* orbital and the formation of a separated impurity band. These strongly localized levels produce strong atomic-like *dd-like* transitions that we can clearly identify in SE.

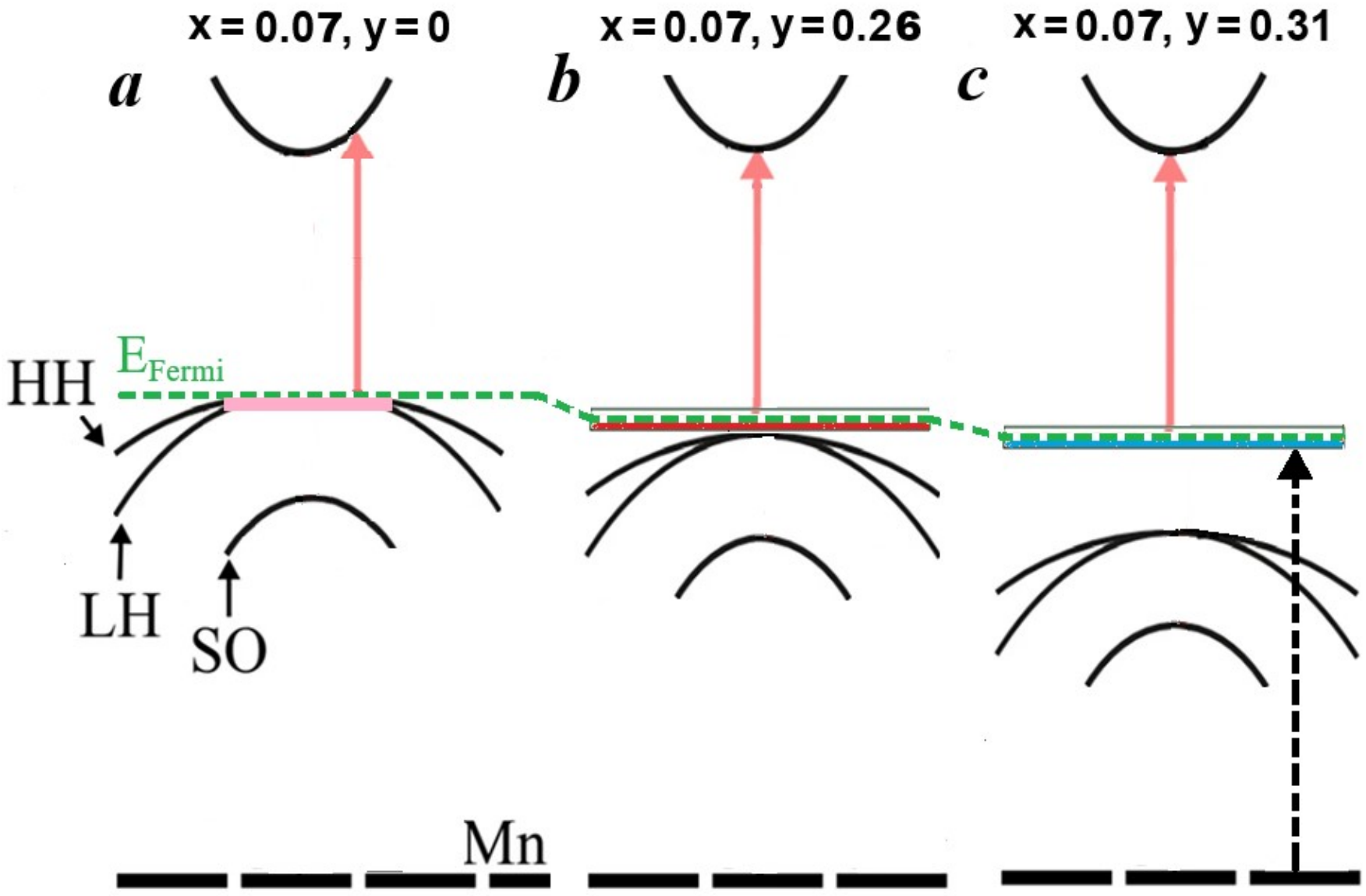

**Fig. 5.** Schematic energy band diagrams for the (*a*) $(Ga_{0.93}Mn_{0.07})As$, (*b*) $(Ga_{0.93}Mn_{0.07})(As_{0.74}P_{0.26})$, (*c*) $(Ga_{0.93}Mn_{0.07})(As_{0.69}P_{0.31})$ layers in the vicinity of the $\mathbf{\Gamma}$ point of the Brillouin zone, showing the emergence of a separated Mn acceptor impurity band in (Ga,Mn)(As,P). The red solid arrows indicate the electronic transitions $E_0$. The Fermi level is denoted by a green dashed line. HH, LH, and SO parabolas represent the heavy-hole, light-hole, and split-off bands, correspondingly. The thick dashed black line denotes the $Mn^{2+}$ *d* core level, while black dashed arrow indicates transitions from this level to the Mn impurity levels in the gap. The *p–d* hybridized states located near the valence band edge are denoted by rose and red colors in the images (*a*) and (*b*), while the *d* states in the impurity band are denoted by blue color in the image (*c*).

Our main finding is summarized in Fig. 5, where we illustrate the tuning of the hybridization of Mn impurity states by P doping. The hybridization of Mn states has been studied using first principles calculations by Mahadevan and Zunger [39] for various transition III-V compounds. In their model, they demonstrate that, in GaAs, the Mn states are strongly hybridized with the valence band states, which are referred to as dangling bond hybrids (DBH). In contrast, in GaN, the Mn states are primarily located on the transition metal and are referred to as a “crystal field resonance” (CFR). In (Ga,Mn)(As,P), we observe a transition from a DBH - like state at low P concentrations to a CFR-like state at high P concentrations. Our SE measurements also demonstrate a pinning of the Fermi level, causing $E_0$ to be virtually independent of P content. However, HARPES measurements reveal what may seem to be a dichotomy, as they show that the valence band shifts up in energy upon Mn doping. This dichotomy relates to the long standing question of the nature of the valence band in (Ga,Mn)As. HARPES alone does not conclusively show whether $E_F$ actually crosses the valence band in the Mn-containing samples (Fig. 4(e)), or whether the valence band simply shifts towards the Fermi level due to the changing lattice spacing, with Mn effectively compensating for P. However, HARPES combined with SE favors the latter scenario for layers with a higher P concentration. Nevertheless, we have clearly shown here that (Ga,Mn)(As,P) offers a versatile platform on which the fundamental aspects of impurity physics can be reliably tuned using chemical controls. This ability complements existing knowledge that the (Ga,Mn)(As,P) system can also be used to tune the anomalous Hall effect [40], the magnetic anisotropy [41] and the Curie temperature [40-42] of the magnetic semiconducting state.

**Acknowledgements.** BAA and XL acknowledge support from National Science Foundation grant DMR-2313441. O.Y., N.T., O.K., V.R., O.K., L.B. and S.M. acknowledge the National Research Foundation of Ukraine for financial support of this research (Project number 2025.07/0271). OY is partly supported by a Fulbright Fellowship through the US Department of State. Funding by the Deutsche Forschungsgemeinschaft (DFG, German Research Foundation), grant no. TRR 173 268565370 (project A02) is gratefully acknowledged, as well as the funding of the instrument by the Federal Ministry of Education and Research (BMFTR) under the framework program ErUM (projects 05K25UM1 and 05K25UMA). We thank DESY (Hamburg, Germany), a member of the Helmholtz Association HGF, for the provision of experimental facilities. Parts of this research were performed at PETRA III using beamline P22.

**Data Availability:** All data that support the findings of this study are included within the article and the Supplemental Material.

## References:

[1] H. Ohno, Making nonmagnetic semiconductors ferromagnetic, *Science* **281**, 951 (1998).

[2] Sh.Fu, K. Kang, K. Shayan, A. Yoshimura, S. Dadras, X. Wang, L. Zhang, S. Chen, N. Liu, A. Jindal, X. Li, A.N. Pasupathy, A.N. Vamivakas, V. Meunier, S. Strauf, E.-H. Yang, Enabling room temperature ferromagnetism in monolayer MoS2 via in situ iron-doping, *et al.*, *Nat. Commun.* **11**, 2034 (2020).

[3] S. Tiwari, M.L. Van de Put, B. Sorée, W.G. Vandenberghe, Magnetic order and critical temperature of substitutionally doped transition metal dichalcogenide monolayers, *npj 2D Mater. Appl.* **5**, 54 (2021).

[4] K. Medjanik, O. Fedchenko, O. Yastrubchak, J. Sadowski, M. Sawicki, L. Gluba, D. Vasilyev, S. Babenkov, S. Chernov, A. Winkelmann, H.J. Elmers, G. Schönhense, Site-specific atomic order and band structure tailoring in the diluted magnetic semiconductor (In,Ga,Mn)As, *Phys. Rev. B* **103**, 075107 (2021).

[5] O. Yastrubchak, J. Sadowski, L. Gluba, J.Z. Domagala, M. Rawski, J. Żuk, M. Kulik, T. Andrearczyk, and T. Wosinski, Ferromagnetism and the electronic band structure in (Ga, Mn)(Bi, As) epitaxial layers, *Appl. Phys. Lett.* **105**, 072402 (2014).

[6] N. Tataryn, L. Gluba, O. Yastrubchak, J. Sadowski, T. Andrearczyk, S. Mamykin, M. Sawicki, T. Wosinski, Valence Band Dispersion in Bi-Doped (Ga,Mn)As Epitaxial Layers, *IEEE Trans. Magn.* **59**, 4100405 (2023).

[7] O. Yastrubchak, *N. Tataryn, L. Gluba, S. Mamykin, J. Sadowski, T. Andrearczyk, J. Z. Domagala, O. Kondratenko, V. Romanyuk, O. Fedchenko, Y. Lytvynenko, O. Tkach, D. Vasilyev, S. Babenkov, K. Medjanik, K. Gas, M. Sawicki, T. Wosinski, G. Schönhense, H.-J. Elmers, Influence of Bi doping on the electronic structure of (Ga,Mn)As epitaxial layers, Sci. Rep.* **13**, 17278 (2023).

[8] O. Yastrubchak, L. Riney, W. Powers, N. Tataryn, S. Mamykin, O. Kondratenko, V. Romanyuk, L. Borkovska, O. Kolomys, L. Khomenkova, J. Wang, X. Liu, J.K. Furdyna B.A.

Assaf, *Band Engineering of Magnetic (Ga,Mn)As Semiconductors by Phosphorus Doping, IEEE Trans. Magn.* **59**, 1–6 (2023).

[9] A. Lemaître, A. Miard, L. Travers, O. Mauguin, L. Largeau, C. Gourdon, V. Jeudy, M. Tran, J.M. George, Strain control of the magnetic anisotropy in (Ga,Mn)(As,P) ferromagnetic semiconductor layers, Appl. Phys. Lett. **93**, 021123 (2008).

[10] R.A. Chapman, W.G. Hutchinson, Photoexcitation and photoionization of neutral nanganese ncceptors in gallium arsenide, *Phys. Rev. Lett.* **18**, 822 (1967).

[11] M.A. Scarpulla, B.L. Cardozo, R. Farshchi, W.M. Hlaing Oo, M.D. McCluskey, K.M. Yu, O.D. Dubon, Ferromagnetism in $Ga_{1-x}Mn_xP$: evidence for inter-Mn exchange mediated by localized holes within a detached impurity band, *Phys. Rev. Lett.* **95**, 207204 (2005).

[12] M. Dobrowolska, K. Tivakornsasithorn, X. Liu, J.K. Furdyna, M. Berciu, K.M. Yu, W. Walukiewicz, Controlling the Curie temperature in (Ga,Mn)As through location of the Fermi level within the impurity band, *Nat. Mater.* **11**, 444 (2012).

[13] T. Dietl, O.H. Ohno, A.F. Matsukura, J. Cibert, E.D. Ferrand, Zener model description of ferromagnetism in zinc-blende magnetic semiconductors, *Science* **287**, 1019 (2000).

[14] B.L. Sheu, R.C. Myers, J.-M. Tang, N. Samarth, D.D. Awschalom, P. Schiffer, M. E. Flatté, Onset of ferromagnetism in low-doped $Ga_{1-x}Mn_xAs$, *Phys. Rev. Lett.* **99**, 227205 (2007).

[15] X. Li, X. Liu, S. Dong, C. Gorsak, J.K. Furdyna, M. Dobrowolska, S.K. Bac, S. Lee, S. Rouvimov, Dependence of ferromagnetic properties on phosphorus concentration in $Ga_{1-x}Mn_xAs_{1-y}P_y$, *J. Vac. Sci. Technol. B* **36,** 02D104 (2018).

[16] O. Yastrubchak, T. Wosinski, L. Gluba, T. Andrearczyk, J.Z. Domagala, J. Żuk, J. Sadowski, Effect of low-temperature annealing on the electronic- and band-structures of (Ga,Mn)As epitaxial layers, *J. Appl. Phys.* **115**, 012009 (2014).

[17] K.Y. Wang, K.W. Edmonds, R.P. Campion, B.L. Gallagher, N.R.S. Farley, C.T. Foxon, M. Sawicki, P. Boguslawski, T. Dietl, Influence of the Mn interstitial on the magnetic and transport properties of (Ga,Mn)As, *J. Appl. Phys.* **95**, 6512 (2004).

[18] O. Yastrubchak, J. Bak-Misiuk, E. Łusakowska, J. Kaniewski, J.Z. Domagala, T. Wosiński, A. Shalimov, K. Regiński, A. Kudla, Strain release in $InGaAs/In_xAl_{1-x}As/InP$ heterostructures, *Physica B: Condensed Matter* **340–342,** 1082 (2003).

[19] O. Yastrubchak, J.Z. Domagała, T. Wosiński, A. Kudła, K. Regiński, Anisotropic strain relaxation in lattice-mismatched III–V epitaxial layers, *Phys. Stat. Sol. (c)* **2,** 1943 (2005).

[20] See Supplemental Material [url] for high-resolution X-ray diffractometry data, magnetic properties, SE data analysis and strain and band gap analysis of $Ga(As_{1-y}P_y)$, which includes Refs. [21-25].

[21] N.L. Dmitruk, O.I. Mayeva, A.V. Korovin, S.V. Mamykin, M.V. Sosnova, O.B. Yastrub chak, Characterization of nanoscaled films on flat and grating substrates as some elements of plasmonics, *Semiconductor Physics, Quantum Electronics & Optoelectronics* **10**, 62 (2007).

[22] R. Redko, S. Mamykin, O. Kondratenko, Y.M. Savchuk, Magnetic field induced anomalous shift of plasmon resonance peak in Al-based plasmon-polariton photodetectors, *Semiconductor Physics, Quantum Electronics & Optoelectronics* **27,** 489 (2024).

[23] I. Vurgaftman, J. R. Meyer, L. R. Ram-Mohan, Band parameters for III–V compound semiconductors and their alloys, *J. Appl. Phys.* **89**, 5815 (2001).

[24] C.G. Van de Walle, Band lineups and deformation potentials in the model-solid theory *Phys. Rev. B* **39**, 1871 (1989).

[25] L. Malikova, F.H. Pollak, O. Gorea, A. Korotcov, Modulation spectroscopy study of a strained layer GaAs/GaAsP multiple quantum well structure, *Journal of Electronic Materials* **29**, 1346 (2000).

[26] L. Gluba, O. Yastrubchak**,** G. Sek, W. Rudno-Rudziński**,** J. Sadowski, M. Kulik, W. Rzodkiewicz, M. Rawski, T. Andrearczyk, J. Misiewicz, T. Wosinski, J. Żuk, On the nature of the Mn-related states in the band structure of (Ga,Mn)As alloys via probing the $E_1$ and $E_1+Delta_1$ optical transitions, *Appl. Phys. Lett.* **105**, 032408 (2014).

[27] N.L. Dmitruk, O.Yu. Borkovskaya, I.B. Mamontova, O.I. Mayeva, O.B. Yastrubchak, Ultraviolet responsivity control in Schottky barrier heterostructures with textured interface, *Thin Solid Films* **364**, 280–283 (2000).

[28] N.L. Dmitruk, M. Klopfleisch, O.I. Mayeva, S.V. Mamykin, E.F. Venger, O.B. Yastrubchak, Multilayer diffraction gratings Al/GaAs as polaritonic photodetectors, *Phys. Stat. Sol. (a)* **184**, 165–174 (2001).

[29] C. Schlueter, A. Gloskovskii, K. Ederer, I. Schostak, S. Piec, I. Sarkar, Yu. Matveyev, P. Lömker, M. Sing, R. Claessen, C. Wiemann, C. M. Schneider, K. Medjanik, G. Schönhense, P. Amann, A. Nilsson, W. Drube, The new dedicated HAXPES beamline P22 at PETRAIII, *AIP Conf. Proc.* **2054**, 040010 (2019).

[30] K. Medjanik, S. V. Babenkov, S. Chernov, D. Vasilyev, B. Schönhense, C. Schlueter, A. Gloskovskii, Yu. Matveyev, W. Drube, H.J. Elmers, G. Schönhense, Progress in HAXPES performance combining full-field k-imaging with time-of-flight recording, *J. Synchrotron Radiat.* **26**, 1996 (2019).

[31] J. Okabayashi, A. Kimura, O. Rader, T. Mizokawa, A. Fujimori, T. Hayashi, M. Tanaka, Angle-resolved photoemission study of $Ga_{1-x}Mn_xAs$, *Phys. Rev. B* **64**, 125304 (2001).

[32] S. Souma, L. Chen, R. Oszwałdowski, T. Sato, F. Matsukura, T. Dietl, H. Ohno, T. Takahashi, Fermi level position, Coulomb gap and Dresselhaus splitting in (Ga,Mn)As, *Sci. Rep.* **6**, 27266 (2016).

[33] K. Medjanik, O. Fedchenko, S. Chernov, D. Kutnyakhov, M. Ellguth, A. Oelsner, B. Schönhense, T.R. Peixoto, P. Lutz, C.H. Min, F. Reinert, Direct 3D mapping of the Fermi surface and Fermi velocity, *Nat. Mater.* **16**, 615 (2017).

[34] S. Adachi, Model dielectric constants of GaP, GaAs, GaSb, InP, InAs, and InSb, *Phys. Rev. B* **35**, 7454 (1987).

[35] O. Yastrubchak, J. Zuk, H. Krzyzanowska, J.Z. Domagala, T. Andrearczyk, J. Sadowski, T. Wosinski, Photoreflectance study of the fundamental optical properties of (Ga,Mn)As epitaxial films, *Phys. Rev. B* **83**, 245201 (2011).

[36] K.M. Yu, W. Walukiewicz, T. Wojtowicz, I. Kuryliszyn, X. Liu, Y. Sasaki, J.K. Furdyna, Effect of the location of Mn sites in ferromagnetic $Ga_{1-x}Mn_xAs$ on its Curie temperature, *Phys. Rev. B* **65,** 201303 (2002).

[37] Y.R. Lee, A.K. Ramdas, A piezomodulation study of the absorption edge and $Mn^{++}$ internal transition in $Cd_{1-x}Mn_xTe$, a prototype of diluted magnetic semiconductors, *Solid. State. Commun.* **51**, 861 (1984)

[38] A.X. Gray, J. Minar, S. Ueda, P.R. Stone, Y. Yamashita, J. Fujii, J. Braun, L. Plucinski, C.M. Schneider, G. Panaccione, H. Ebert, O.D. Dubon, K. Kobayashi, C.S. Fadley, Bulk electronic structure of the dilute magnetic semiconductor $Ga_{1-x}Mn_xAs$ through hard X-ray angle-resolved photoemission, *Nat. Mater.* **11**, 957–962 (2012).

[39] P. Mahadevan, A. Zunger, First-principles investigation of the assumptions underlying model-Hamiltonian approaches to ferromagnetism of 3 d impurities in III-V semiconductors., *Phys. Rev. B*, **69,** 115211 (2004).

[40] X. Liu, S. Dong, L. Riney, J. Wang, Y.L. Wang, R.K. Zheng, S.K. Bac, J. Kossut, M. Dobrowolska, B.A. Assaf, J.K. Furdyna, Crossover behavior of the anomalous Hall effect in $Ga_{1-x}Mn_xAs_{1-y}P_y$ across the metal-insulator transition, *Phys. Rev. B* **103,** 214437 (2021).

[41] M. Cubukcu, H.J. von Bardeleben, J.L. Cantin, A. Lemaître, Temperature induced in-plane/out-of-plane magnetization transition in ferromagnetic $Ga_{0.93}Mn_{0.07}As_{0.94}P_{0.06}$/(100) GaAs thin films, *Appl. Phys. Lett.* **96**, 102502 (2010).

[42] S. Dong, L. Riney, X. Liu, L. Guo, R.K. Zheng, X. Li, S.-K. Bac, J. Kossut, M. Dobrowolska, B.A. Assaf, J.K. Furdyna, *Phys. Rev. Materials* **5**, 014402 (2021).

# Supplemental Material

## High-resolution X-ray diffractometry data

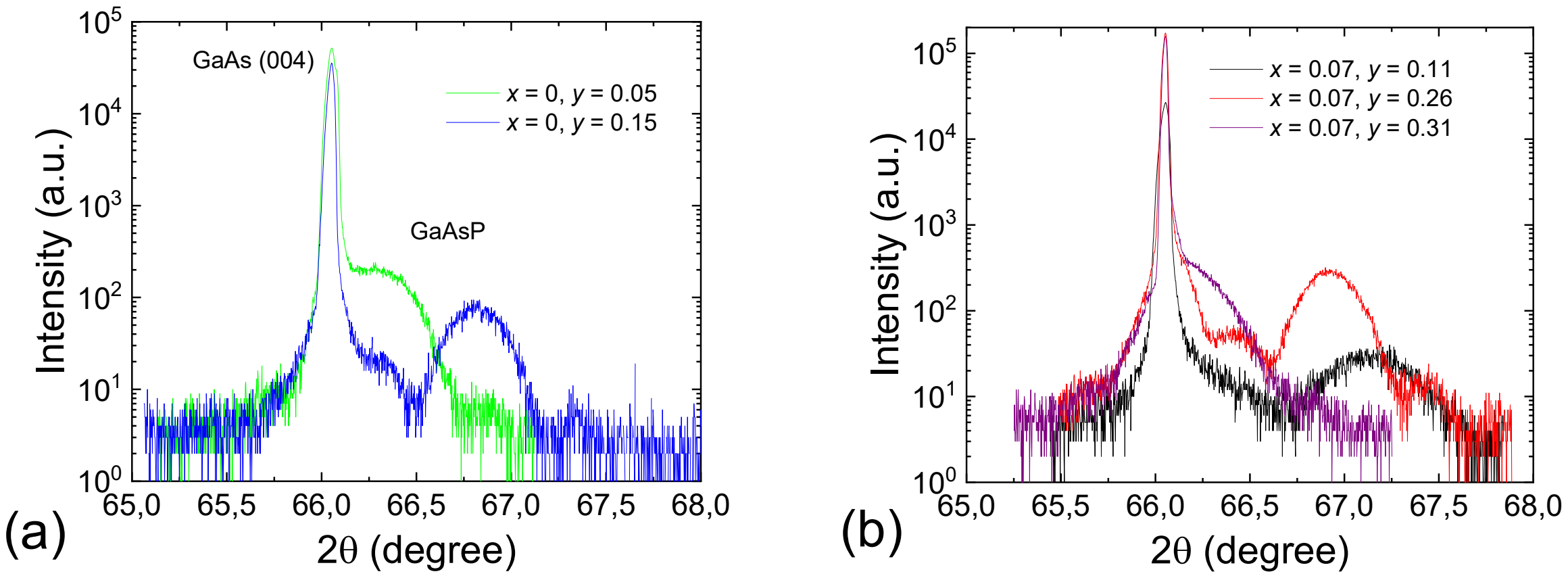

**Fig. S1** HR-XRD spectra for $2\theta$-$\omega$ coupled scans on the series of pristine (a) $GaAs_{1-y}P_y$ and (b) $Ga_{1-x}Mn_xAs_{1-y}P_y$ epitaxial layers grown on p-type (001) GaAs substrates. The concentrations of Mn and P for each sample shown in the figure were calculated based on these spectra.

All epitaxial layers exhibited excellent crystalline quality and were grown under tensile strain. This strain is characterized by the misfit f and the out-of-plane strain $\varepsilon_{\perp}$. The component of the strain tensor perpendicular to the film/substrate surface is defined as:

$$\varepsilon_{\perp} = \frac{c - a_{relax}}{a_{relax}}, \qquad \text{Eq. (S1)}$$

where $c$ - the vertical lattice parameter and $a_{relax}$ - relaxed lattice parameter, calculated from HRXRD data. The strain value is smaller for all (Ga,Mn)(As,P) layers compared to Ga(As,P) layers with a similar As:P ratio and consistent with Mn partially compensating the lattice mismatch generated by introduction of P.

## Magnetic properties data

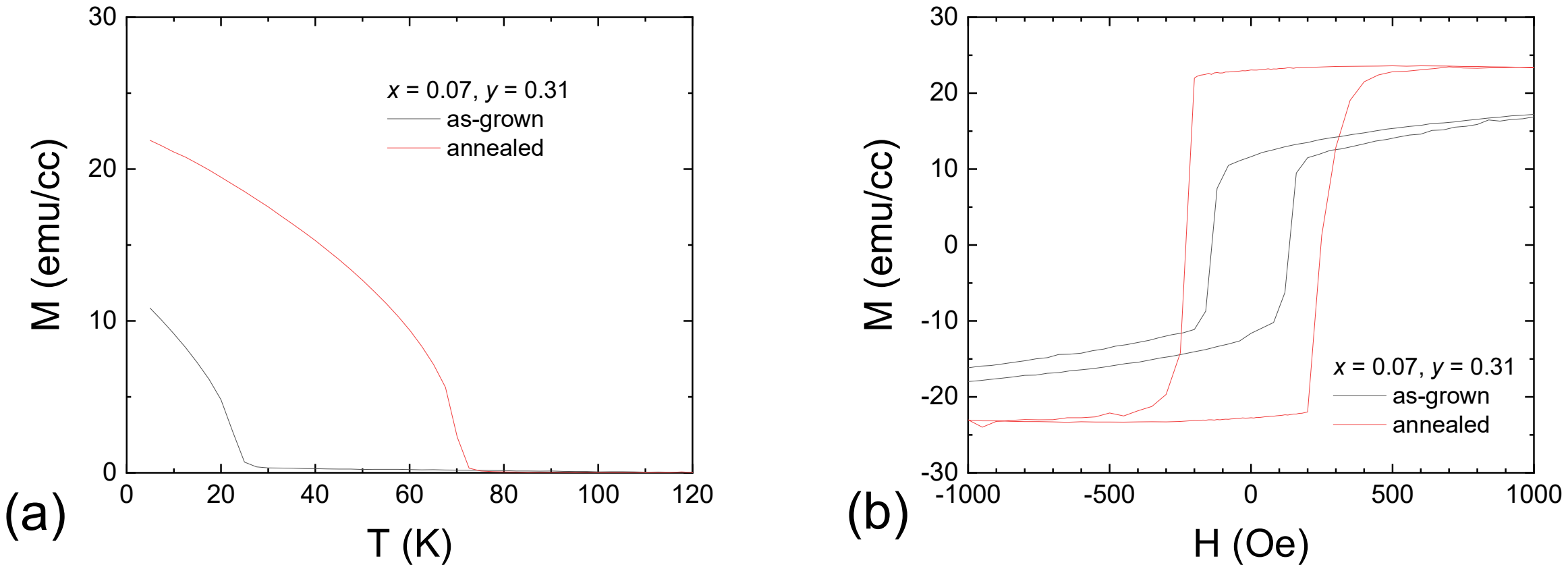

**Fig. S2** (a) Temperature dependences of magnetization measured along out of plane [001] axis for as-grown (black line) and annealed (red line) $(Ga_{0.93}Mn_{0.07})$ $(As_{0.69}P_{0.31})$ samples. (b) Corresponding hysteresis loops measured at T = 5K with magnetic field applied along out-of-plane [001] axis for those samples.

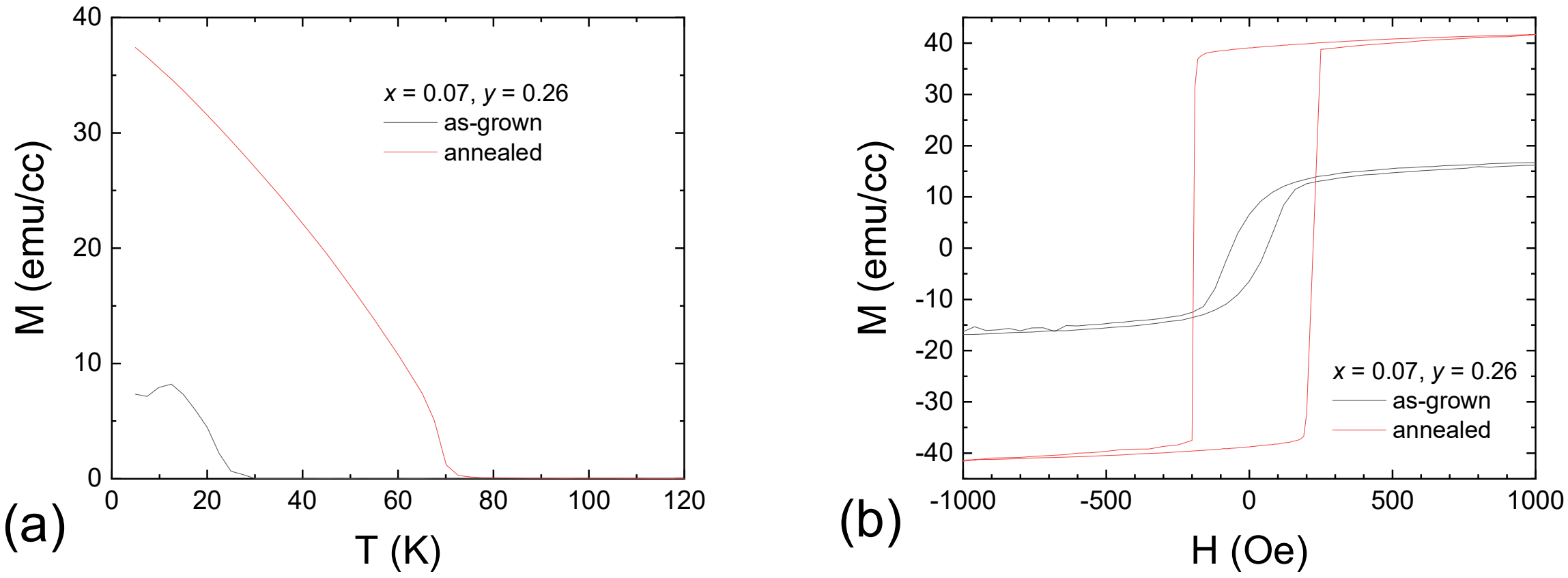

**Fig. S3** (a) Temperature dependences of magnetization measured along out of plane [001] axis for as-grown (black line) and annealed (red line) $(Ga_{0.93}Mn_{0.07})(As_{0.74}P_{0.26})$ samples. (b) Corresponding hysteresis loops measured at T = 5K with magnetic field applied along out-of-plane [001] axis for those samples.

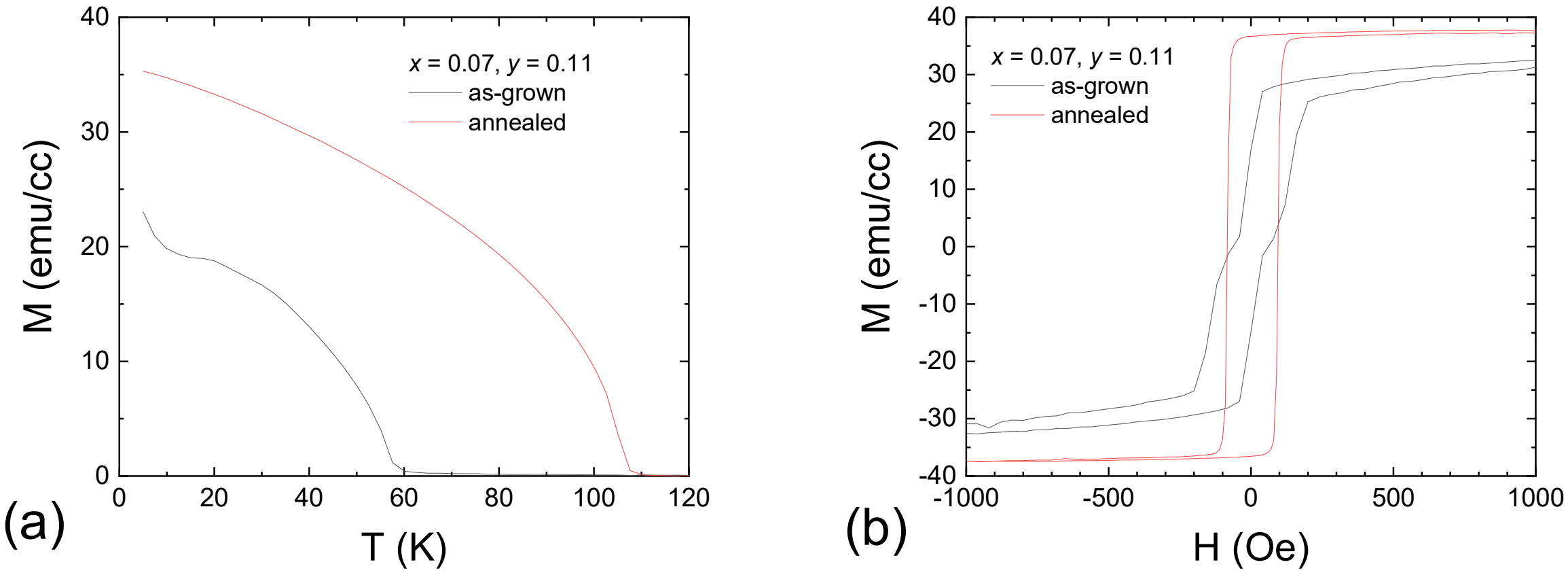

**Fig. S4** (a) Temperature dependences of magnetization measured along out of plane [001] axis for as-grown (black line) and annealed (red line) $(Ga_{0.93}Mn_{0.07})(As_{0.89}P_{0.11})$ samples. (b) Corresponding hysteresis loops measured at T = 5K with magnetic field applied along out-of-plane [001] axis for those samples.

## Spectroscopic ellipsometry data analysis

To investigate the optical properties of GaAs-based materials we employed a model based on the set of critical-point energies [21,22]. These energies include $E_0$, $E_0+\Delta_0$ (representing $\mathbf{\Gamma_8 \rightarrow \Gamma_6}$ optical transitions with a valence band split-off energy $\Delta_0$), $E_1$, $E_1+\Delta_1$ (representing $\mathbf{L_{4,5} \rightarrow L_6}$ optical transitions), $E_2$, $E_2+\Delta_2$ (representing $\mathbf{X_7 \rightarrow X_6}$ transitions), and $E'_0$ (representing $\mathbf{\Gamma_8 \rightarrow \Gamma'_8}$ transitions). In addition to these, we also considered the indirect optical transitions $\mathbf{\Gamma_8 \rightarrow L_6}$ and $\mathbf{\Gamma_8 \rightarrow X_6}$, along with their corresponding energies, while constructing the dielectric function. Furthermore, we accounted for the contribution of free electrons to light scattering, described by the Drude component of the complex dielectric function. This allowed us to estimate the concentration level ($N$) and mobility ($\mu$) of free holes.

The dielectric function $\varepsilon(E)$ for ellipsometric data analysis can be expressed by the following equation:

$$\varepsilon(E) = \varepsilon_1(E) + i \cdot \varepsilon_2(E), \qquad \text{Eq. (S2)}$$

where the real part of dielectric permittivity is $\varepsilon_1(E) = -\frac{\left(\frac{E_p}{E}\right)^2}{1+\left(\frac{E_\Gamma}{E}\right)^2}$, the imaginary part of dielectric permittivity is $\varepsilon_2(E) = \frac{E_\Gamma}{E}\frac{\left(\frac{E_p}{E}\right)^2}{1+\left(\frac{E_\Gamma}{E}\right)^2}$. The parameters $E_p$ and $E_\Gamma$ represent the plasma energy and the broadening, respectively, which is associated with the scattering frequency.

The results of SE measurements and the corresponding fits are presented in **Table S-I** and depicted in **Fig. S5.** Despite attempting to etch the oxide layer using HCl, we incorporated an oxide layer with a thickness of 0.1-2.0 nm in the optical fit model.

***a***

**$x = 0$, $y = 0.05$**

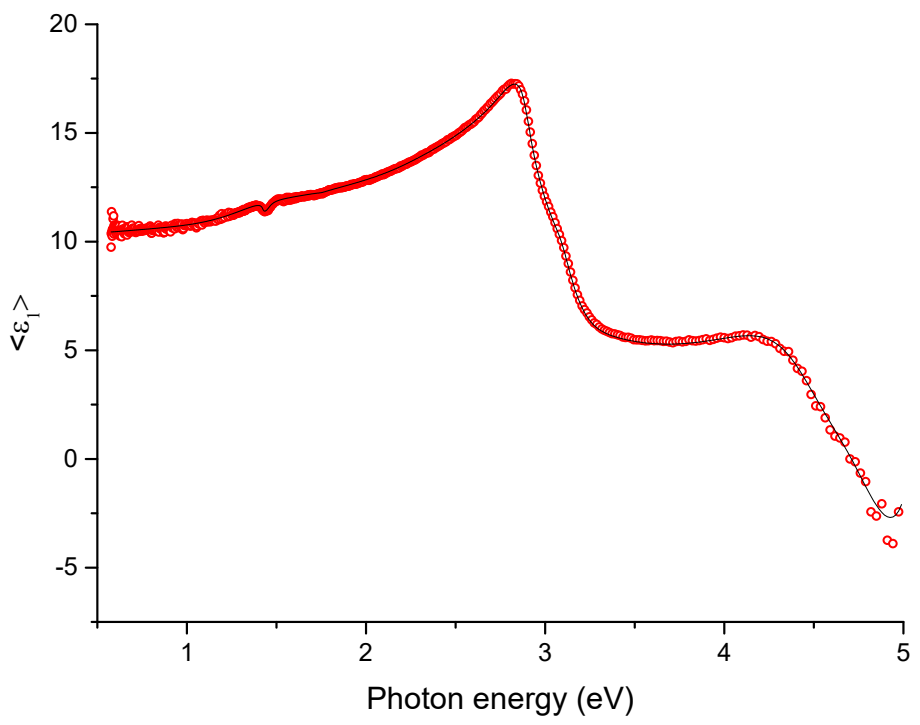

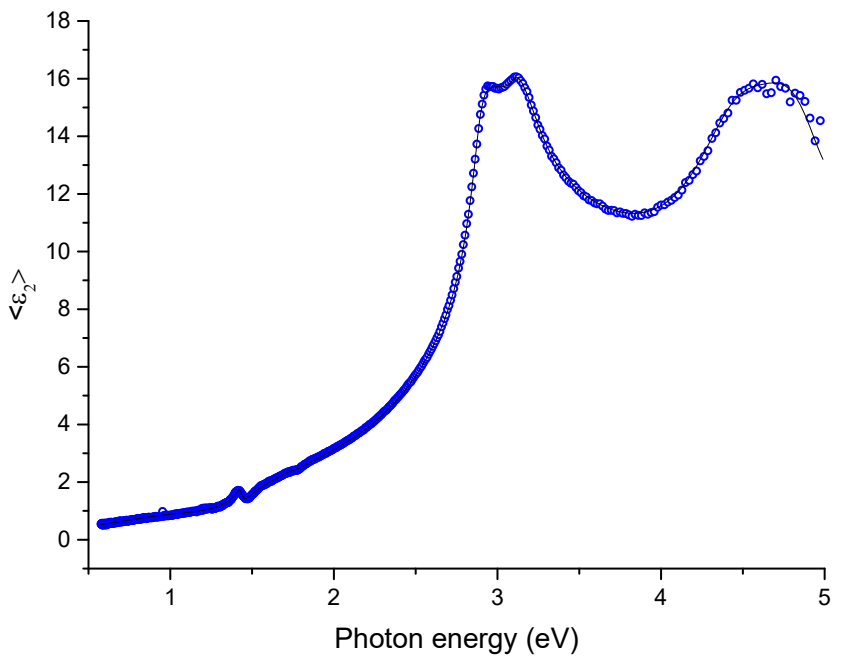

**$x = 0$, $y = 0.15$**

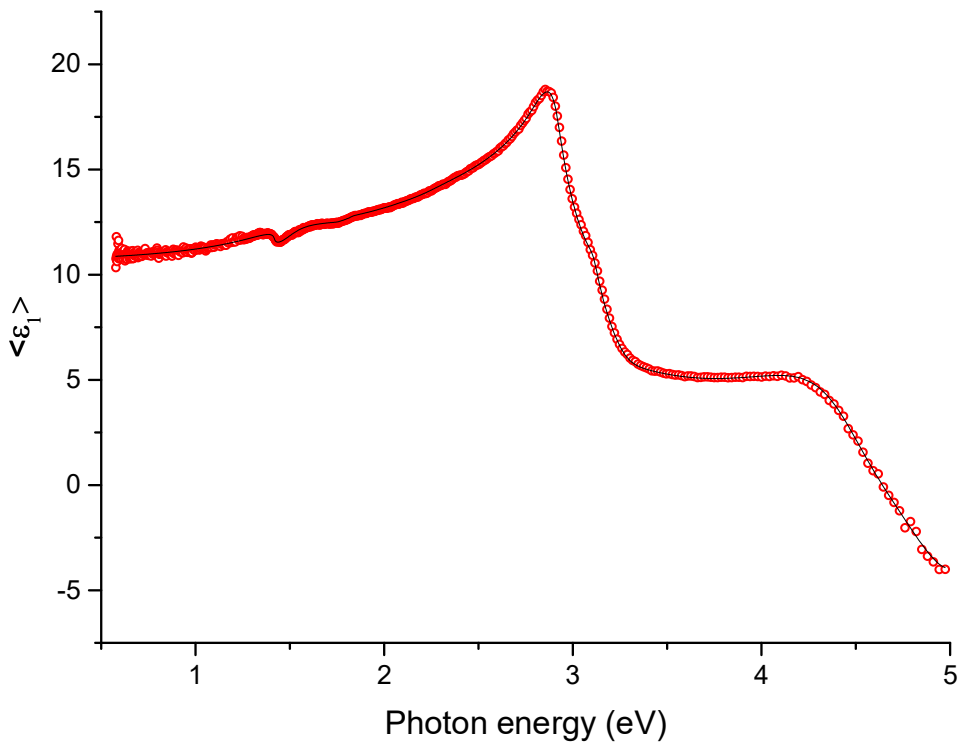

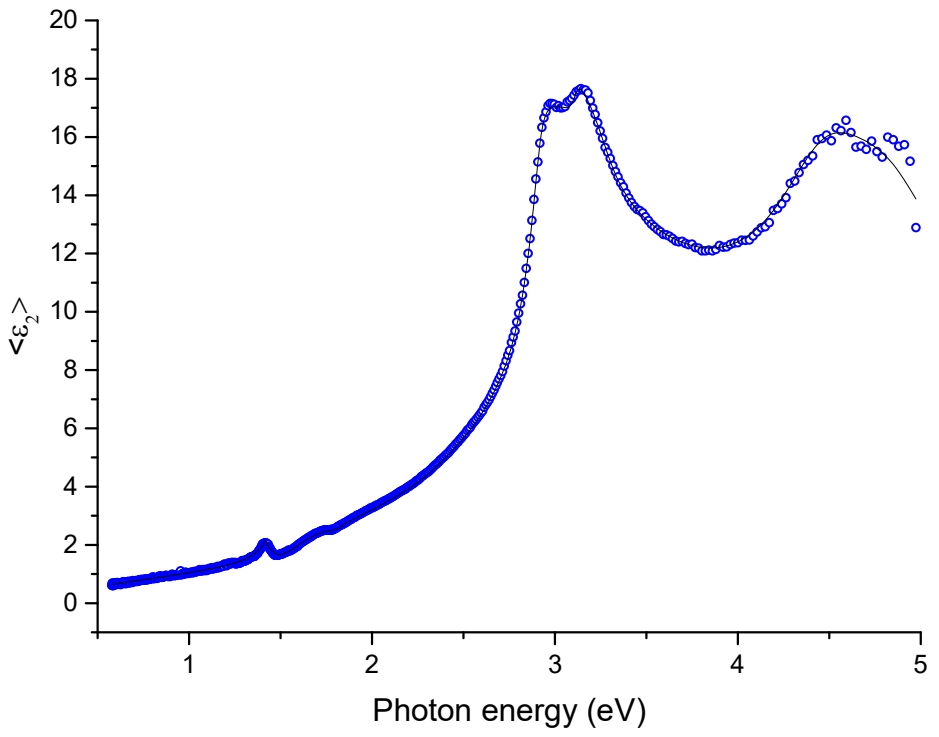

**Table S-I(a)**

| Sample | $x = 0, y = 0.05$ | $x = 0, y = 0.15$ |
| --- | --- | --- |
| *D*_thikness [nm] | 45.76 ± 5.0 | 45.92 ± 0.8 |
| $E_0$ (Gamma Adachi 3D M0) [eV] | 1.458 ± 0.020 | 1.494 ± 0.003 |
| $E_0$+Delta$_0$ (Adachi 3D M0) [eV] | 1.811 ± 4.0 | 1.831 ± 0.008 |
| $E_1$ (L Adachi 2D M0) [eV] | 2.874 ± 0.008 | 2.901 ± 0.006 |
| $E_1$+Delta$_1$ (Adachi 2D M0) [eV] | 3.098 ± 0.007 | 3.112 ± 0.006 |
| $E_2$ (X Adachi DHO) [eV] | 4.494 ± 0.026 | 4.499 ± 0.037 |
| $E_2$+Delta$_2$ (Adachi DHO) [eV] | 4.864 ± 0.014 | 4.900 ± 0.051 |
| E_ID_GL (IL Adachi IBGT) [eV] | 2.277 ± 0.6 | 1.789 ± 0.052 |
| E_ID_GX (IX Adachi IBGT) [eV] | 2.256± 0.800 | 2.229 ± 0.023 |
| Lorentz *A* | - | - |
| Lorentz $E_L$ [eV] | - | - |
| *Gamma* $E_L$ [eV] | - | - |
| Product ($A$* *Gamma*) | - | - |
| $N$ (p-type) [$cm^{-3}$] | 1.2E+20 ± 9.8E+21 | 1.3E+17 ± 1.6E+20 |
| $\mu$ (p-type) [$cm^2$/Vs] | 1.28 ± 8.0 | 1.54 ± 3.50 |
| Fit quality ($R^2$) | 0.99949 | 0.99977 |

***b***

**$x$ = 0.07, $y$ = 0.11, as-grown**

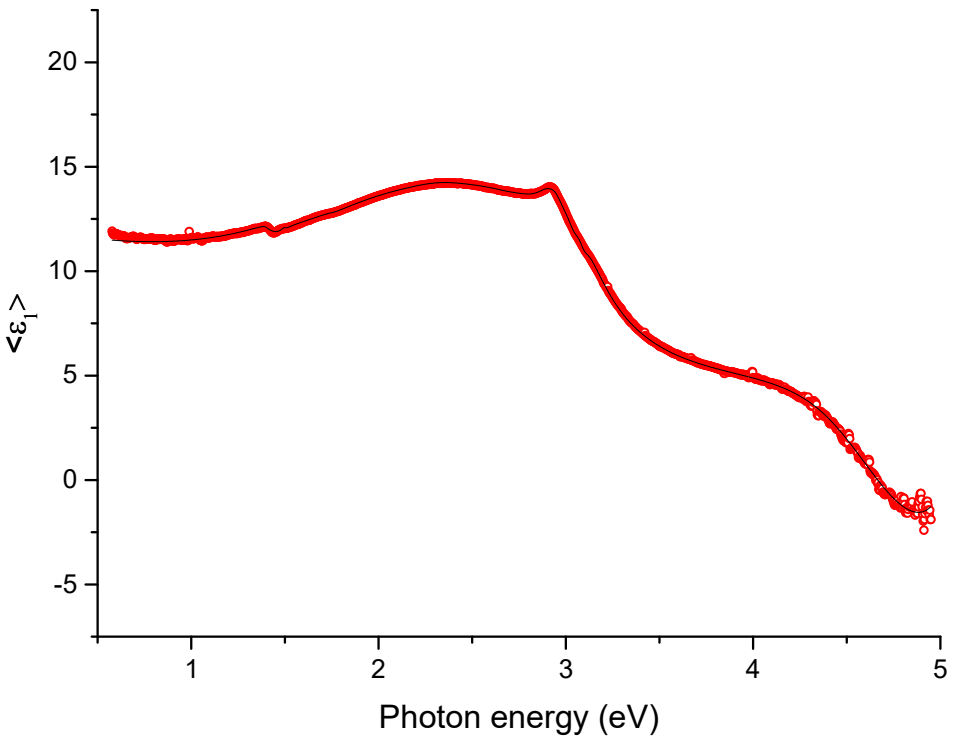

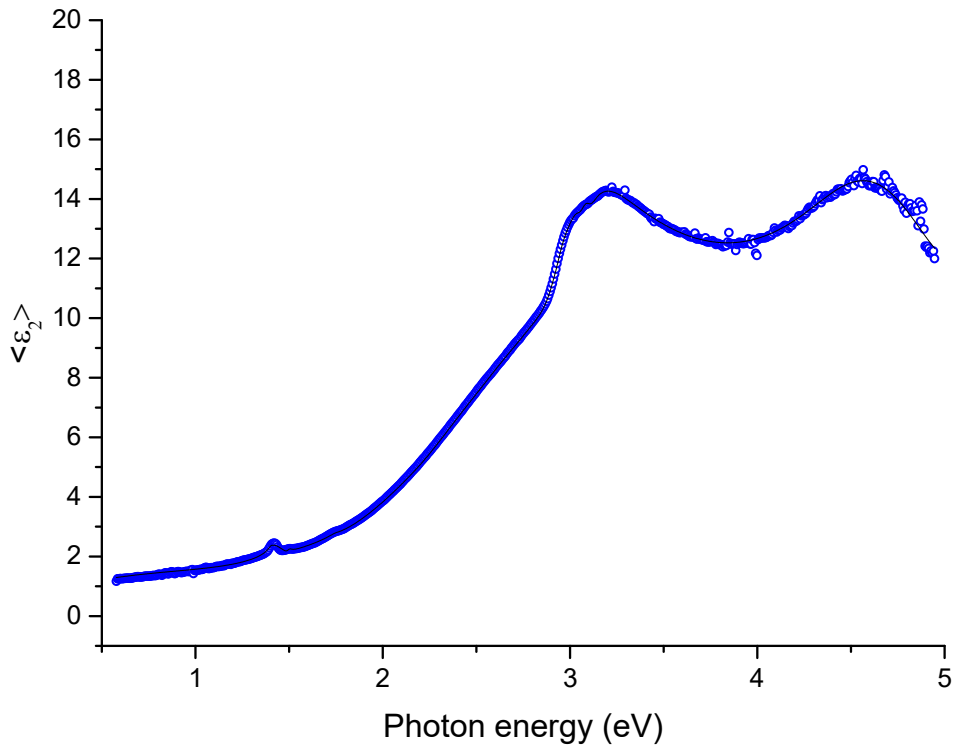

**$x$ = 0.07, $y$ = 0.11, annealed**

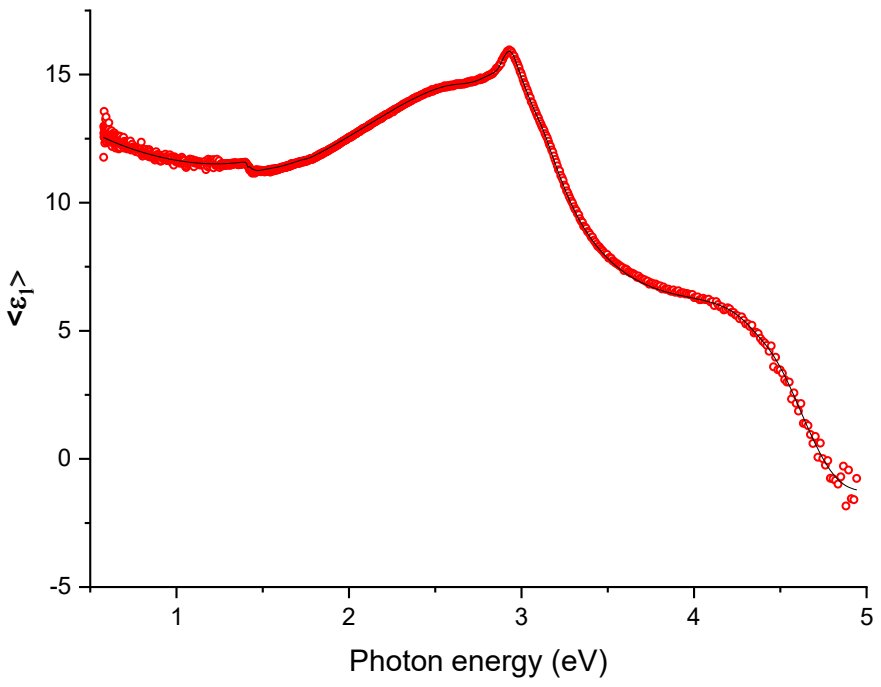

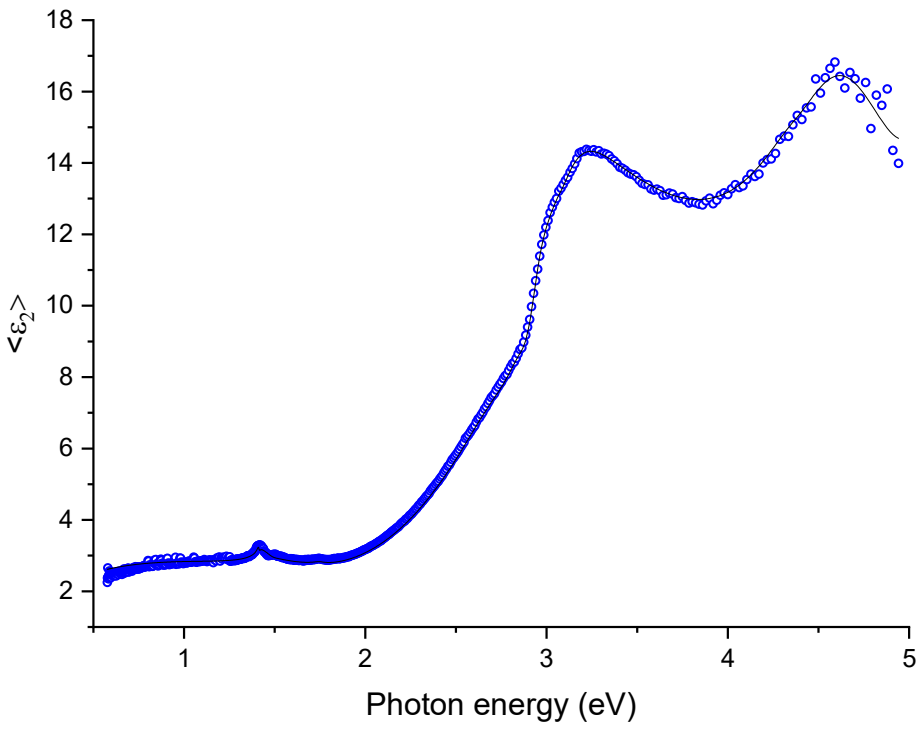

**Table S-I(b)**

| Sample | $x$ = 0.07, $y$ = 0. 11 | $x$ = 0.07, $y$ = 0. 11 annealed |
|---|---|---|
| $D$_thikness [nm] | 30 | 30 |
| $E_0$ (Gamma Adachi 3D M0) [eV] | 1.500 ± 0.004 | 1.490 ± 0.020 |
| $E_0$+Delta$_0$ (Adachi 3D M0) [eV] | 1.800 ± 0.100 | 1.750 ± 0.100 |
| $E_1$ (L Adachi 2D M0) [eV] | 2.838 ± 0.017 | 2.885 ± 0.020 |
| $E_1$+Delta$_1$ (Adachi 2D M0) [eV] | 3.087 ± 0.009 | 3.110 ± 0.058 |
| $E_2$ (X Adachi DHO) [eV] | 4.779 ± 0.009 | 4.663 ± 0.023 |
| $E_2$+Delta$_2$ (Adachi DHO) [eV] | 5.168 ± 0.023 | 5.120 ± 0.050 |
| E_ID_GL (IL Adachi IBGT) [eV] | 1.450 ± 0.063 | 1.453 ± 0.073 |
| E_ID_GX (IX Adachi IBGT) [eV] | 2.171 ± 0.033 | 2.249 ± 1.100 |
| Lorentz $A$ | 0.024 ± 0.100 | 0.280 ± 0.500 |
| Lorentz $E_L$ [eV] | 2.675 ± 0.120 | 2.723 ± 0.130 |
| *Gamma* $E_L$ [eV] | 0.339 ± 0.470 | 0.531 ± 0.280 |
| Product ($A$* *Gamma*) | 0.008 | 0.149 |
| $N$ (p-type) [$cm^{-3}$] | 6.55E+20 ± 0.69E+20 | 1.61E+21 ± 0.08E+21 |
| $\mu$ (p-type) [$cm^2$/Vs] | 2.69 ± 0.50 | 2.18 ± 0.21 |
| Fit quality ($R^2$) | 0.99984 | 0.99924 |

***c***

**$x$ = 0.07, $y$ = 0.26, as-grown**

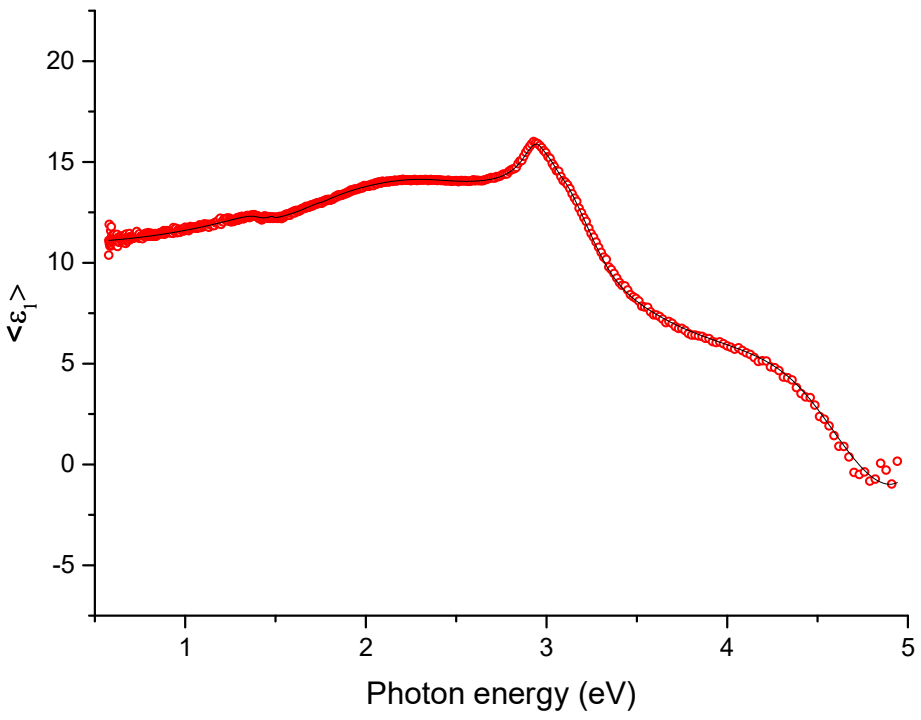

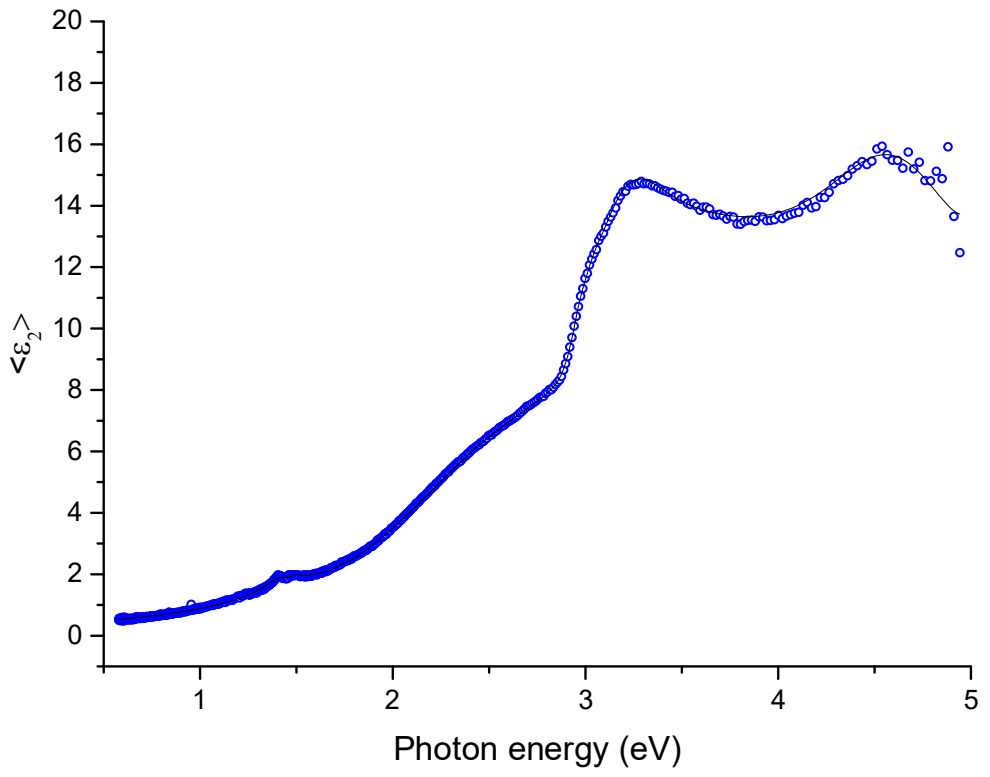

**$x$ = 0.07, $y$ = 0.26, annealed**

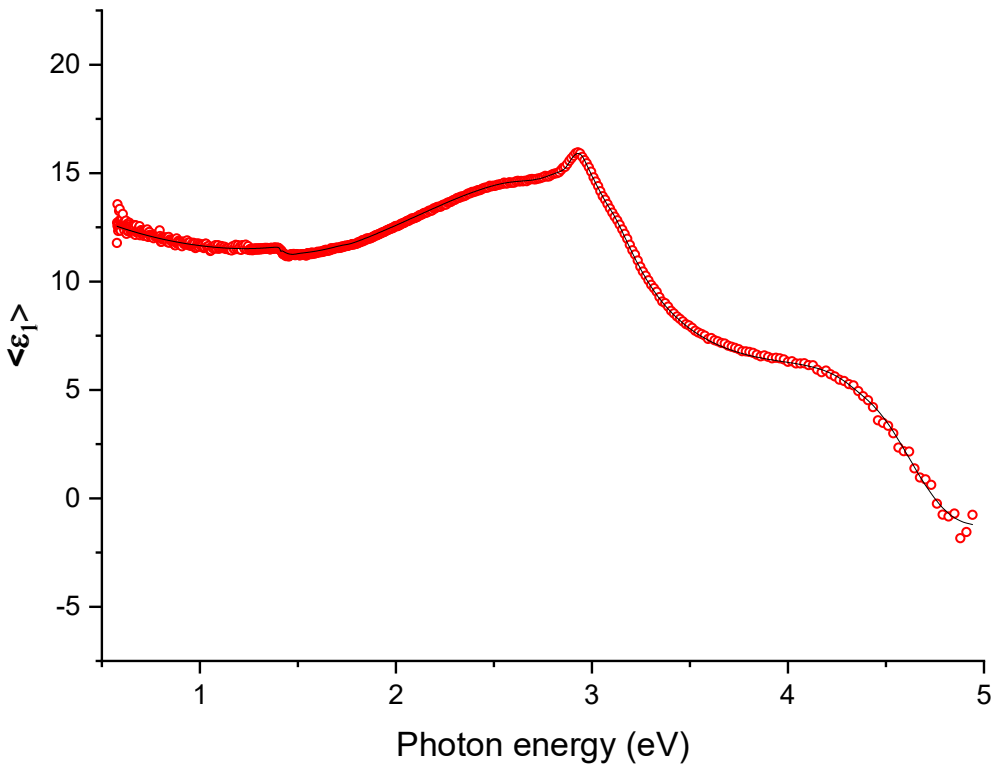

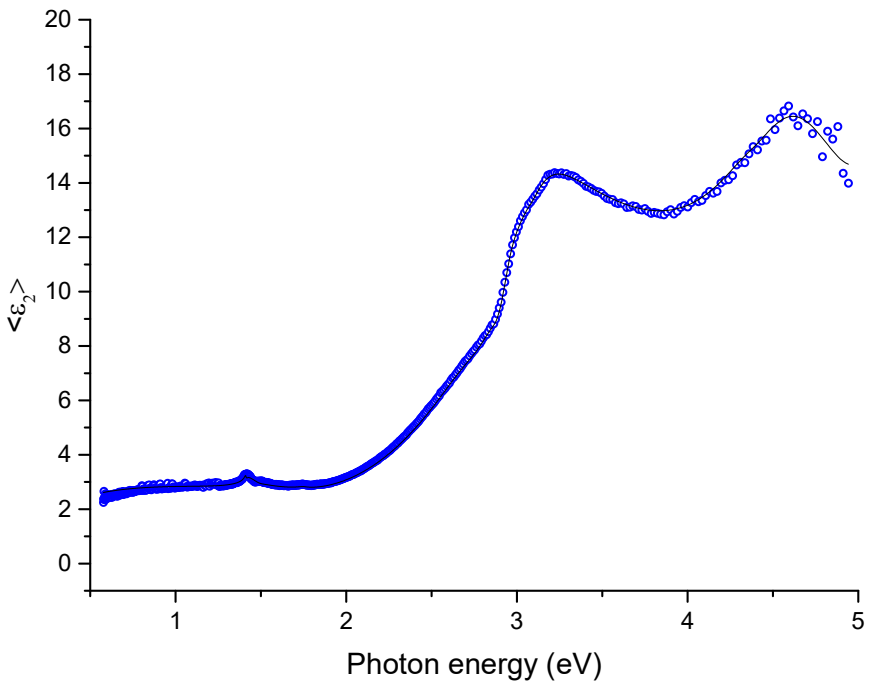

**Table S-I(c)**

| Sample | $x$ = 0.07, $y$ = 0. 26 | $x$ = 0.07, $y$ = 0. 26 annealed |
| --- | --- | --- |
| *D*_thikness [nm] | 30 | 30 |
| $E_0$ (Gamma Adachi 3D M0) [eV] | 1.485 ± 0.004 | 1.472 ± 0.006 |
| $E_0$+Delta$_0$ (Adachi 3D M0) [eV] | 1.721 ± 0.15 | 1.655 ± 0.009 |
| $E_1$ (L Adachi 2D M0) [eV] | 2.833 ± 0.027 | 2.915 ± 0.038 |
| $E_1$+Delta$_1$ (Adachi 2D M0) [eV] | 3.018 ± 0.088 | 3.214 ± 0.029 |
| $E_2$ (X Adachi DHO) [eV] | 4.697 ± 0.052 | 4.733 ± 0.016 |
| $E_2$+Delta$_2$ (Adachi DHO) [eV] | 5.096 ± 0.016 | 5.127 ± 0.066 |
| E_ID_GL (IL Adachi IBGT) [eV] | 1.61 ± 0.3 | 1.631 ± 0.170 |
| E_ID_GX (IX Adachi IBGT) [eV] | 2.10 ± 0.4 | 1.996 ± 1.700 |
| Lorentz $A$ | 0.065 ± 1.200 | 0.022 ± 0.220 |
| Lorentz $E_L$ [eV] | 2.68 ± 2.000 | 2.60 ± 0.130 |
| *Gamma* $E_L$ [eV] | 1.79 ± 0.37 | 0.45 ± 0.700 |
| Product (*A* Gamma*) | 0.12 | 0.010 |
| $N$ (p-type) [$cm^{-3}$] | 7.2E+20 ± 10.00E+20 | 6.01E+20 ± 12.00E+20 |
| $μ$ (p-type) [$cm^2$/Vs] | 2.45 ± 4.50 | 2.08 ± 6.70 |
| Fit quality ($R^2$) | 0.99971 | 0.99983 |

***d***

**$x$ = 0.07, $y$ = 0.31, as-grown**

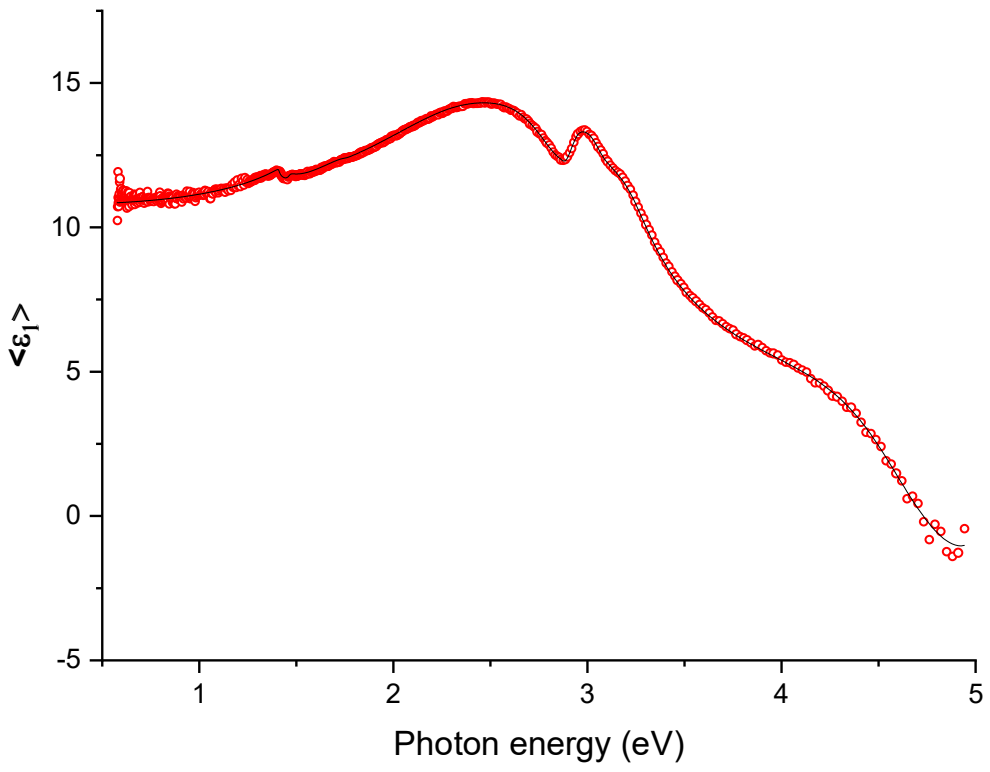

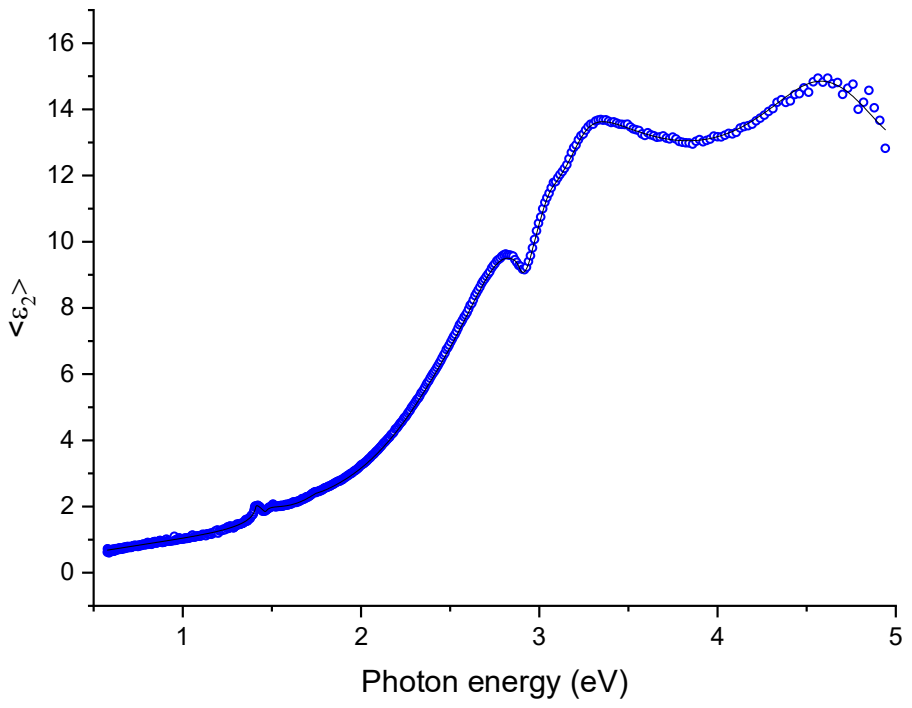

**$x$ = 0.07, $y$ = 0.31, annealed**

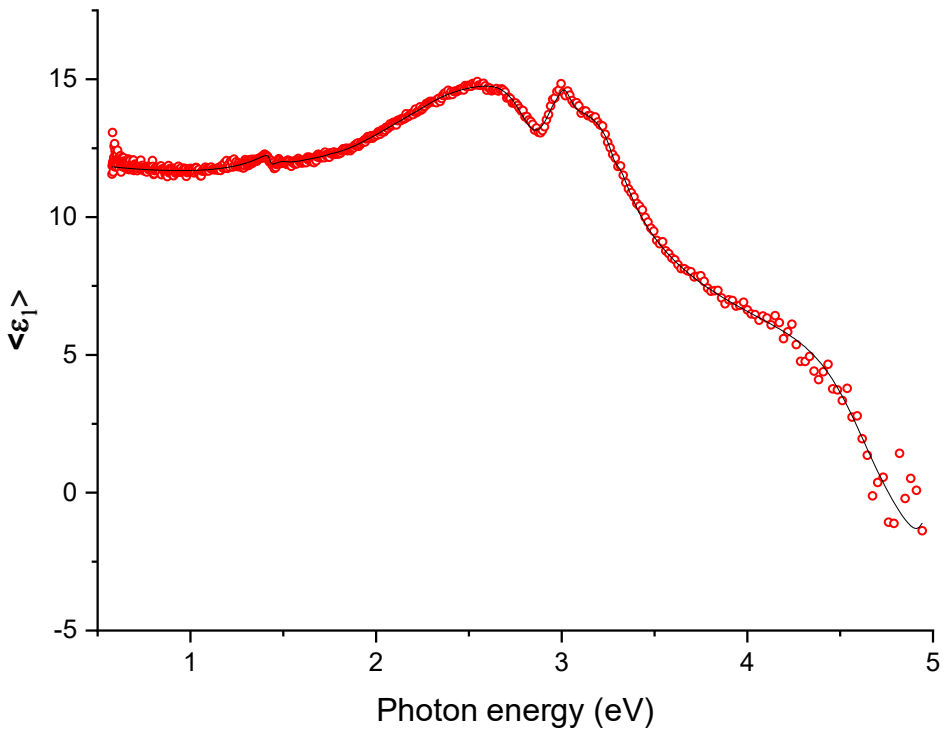

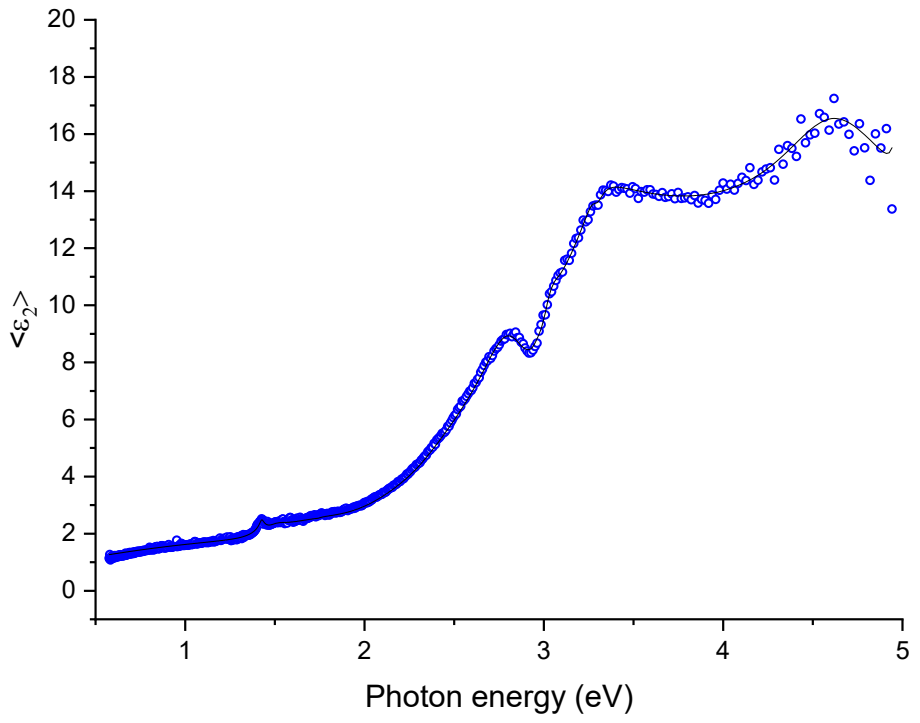

**Table S-I(d)**

| Sample | $x$ = 0.07, $y$ = 0. 31 | $x$ = 0.07, $y$ = 0. 31 annealed |
| --- | --- | --- |
| *D*_thikness [nm] | 30 | 30 |
| $E_0$ (Gamma Adachi 3D M0) [eV] | 1.466 ± 0.005 | 1.495 ± 0.015 |
| $E_0$+Delta$_0$ (Adachi 3D M0) [eV] | 1.670 ± 0.03 | 1.693 ± 0.050 |
| $E_1$ (L Adachi 2D M0) [eV] | 3.004 ± 0.02 | 3.018 ± 0.008 |
| $E_1$+Delta$_1$ (Adachi 2D M0) [eV] | 3.214 ± 0.04 | 3.292 ± 0.026 |
| $E_2$ (X Adachi DHO) [eV] | 4.678 ± 0.07 | 4.653 ± 0.093 |
| $E_2$+Delta$_2$ (Adachi DHO) [eV] | 5.185 ± 0.17 | 4.998 ± 0.038 |
| E_ID_GL (IL Adachi IBGT) [eV] | 1.431 ± 0.25 | 1.776 ± 0.057 |
| E_ID_GX (IX Adachi IBGT) [eV] | 1.833 ± 0.12 | 2.231 ± 0.048 |
| Lorentz $A$ | 1.090 ± 0.27 | 0.346 ± 0.150 |
| Lorentz $E_L$ [eV] | 2.888 ± 0.03 | 2.830 ± 0.016 |
| *Gamma* $E_L$ [eV] | 0.656 ± 0.08 | 0.342 ± 0.065 |
| Product (*A* Gamma*) | 0.715 | 0.118 |
| $N$ (p-type) [$cm^{-3}$] | 1.44E+20 ± 5.60E+20 | 3.20E+21 ± 3.00E+21 |
| $\mu$ (p-type) [$cm^2/Vs$] | 2.35 ± 15.38 | 0.79 ± 1.60 |
| Fit quality ($R^2$) | 0.99958 | 0.99903 |

**Fig. S5.** Spectral dependencies of $\varepsilon_1$ - real part and $\varepsilon_2$ - imaginary part of the pseudo dielectric function for the as-grown Ga(As,P)/GaAs (***a***), and the as-grown and annealed $(Ga_{0.93}Mn_{0.07})(As_{0.89}P_{0.11})/GaAs$ (***b***), $(Ga_{0.93}Mn_{0.07})(As_{0.74}P_{0.26})/GaAs$ (***c***), and $(Ga_{0.93}Mn_{0.07})(As_{0.69}P_{0.31})/GaAs$ (***d***) heterosctructures.

## Strain and band gap analysis of $Ga(As_{1-y}P_y)$

The electronic band structure of $Ga(As_{1-y}P_y)$ epitaxial layers grown on (001) GaAs substrates was analyzed to determine the effect of composition and epitaxial strain on the optical band gap [23-25]. The unstrained (bulk) band gap at 300 K was calculated using the standard empirical relation:

$$E_0(y) = 1.424 + 1.150y + 0.176y^2. \qquad \text{Eq. (S3)}$$

The out-of-plane ($\varepsilon_{\perp}$) strain components were evaluated. The measured vertical lattice parameter ($c$) is smaller than the relaxed lattice parameter ($a_{\text{relax}}$) for both samples, confirming an in-plane biaxial tension with corresponding out-of-plane compressive deformation. The out-of-plane ($\varepsilon_{\perp}$) strain components were evaluated. The measured vertical lattice parameter ($c$) is smaller than the relaxed lattice parameter ($a_{\text{relax}}$) for both samples, confirming an in-plane biaxial tension with corresponding out-of-plane compressive deformation.

Biaxial tensile strain modifies the band structure through two primary mechanisms: a hydrostatic deformation, which shrinks the overall band gap, and a shear deformation, which lifts the degeneracy of the valence band at the $\Gamma$-point. Under biaxial tension, the light hole (LH) band shifts above the heavy hole (HH) band, determining the new fundamental band edge. The calculated unstrained and strained energies are summarized in the table **Table S-II.**

**Table S-II.** Unstrained band gap, $E_{0,}$ strain-induced energy shift, $\Delta E_0$(strain) and effective strained band gap LH, $E_0$ (strain) calculated for $Ga(As_{1-y}P_y)$ with $y = 0.05$ and 0.15.

| Sample | $\boldsymbol{x = 0, y = 0.05}$ | $\boldsymbol{x = 0, y = 0.15}$ |
| --- | --- | --- |
| Unstrained band bap, $E_0$ | 1.484 eV | 1.599 eV |
| Strain-induced energy shift, $\Delta E_0$(strain) | -0.023 eV | -0.066 eV |
| Effective strained sand gap LH, $E_0$ (strain) | 1.461 eV | 1.533 eV |

The incorporation of phosphorus increases the fundamental band gap of the alloy compared to pure GaAs. However, the inherent biaxial tensile strain driven by the lattice mismatch partially counteracts this increase.

## References:

[21] N.L.Dmitruk, O.I. Mayeva, A.V. Korovin, S.V. Mamykin, M.V. Sosnova, O.B. Yastrubchak, Characterization of nanoscaled films on flat and grating substrates as some elements of plasmonics, *Semiconductor Physics, Quantum Electronics & Optoelectronics* **10**, 62 (2007).

[22] R. Redko, S. Mamykin, O. Kondratenko, Y.M. Savchuk, Magnetic field induced anomalous shift of plasmon resonance peak in Al-based plasmon-polariton photodetectors, *Semiconductor Physics, Quantum Electronics & Optoelectronics* **27,** 489 (2024).

[23] I. Vurgaftman, J. R. Meyer, L. R. Ram-Mohan, Band parameters for III–V compound semiconductors and their alloys, *J. Appl. Phys.* **89**, 5815 (2001).

[24] C.G. Van de Walle, Band lineups and deformation potentials in the model-solid theory *Phys. Rev. B* **39**, 1871 (1989).

[25] L. Malikova, F.H. Pollak, O. Gorea, A. Korotcov, Modulation spectroscopy study of a strained layer GaAs/GaAsP multiple quantum well structure, *Journal of Electronic Materials* **29**, 1346 (2000).